%% file: main.tex
\documentclass[11pt,letterpaper]{article}

\usepackage[margin=1in]{geometry}
\usepackage[T1]{fontenc}
\usepackage{lmodern}
\usepackage{microtype}
\usepackage{amsmath,amssymb,amsthm,mathtools}
\usepackage{aliascnt}
\usepackage{array,booktabs}
\usepackage{enumitem}
\usepackage{needspace}
\usepackage{xcolor}
\usepackage{url}
\usepackage[hidelinks]{hyperref}
\usepackage[nameinlink,capitalise,noabbrev]{cleveref}

\input{macros}

\hypersetup{
  pdftitle={Counting Stable Matchings: One-Sided Entropy and Sharp Stable-Pair Bounds},
  pdfauthor={Huibo Xu},
  pdfsubject={One-sided entropy, rotation-boundary slack, and sharp stable-pair counting},
  pdfkeywords={stable matching, entropy method, revealed edges, rotation poset, extremal counting}
}

\title{Counting Stable Matchings:\\One-Sided Entropy and Sharp Stable-Pair Bounds}
\author{Huibo Xu\\Nanyang Technological University}
\date{}

\begin{document}
\hypersetup{pageanchor=false}
\maketitle
\thispagestyle{empty}

\begin{abstract}
  \normalsize
  \input{sections/00_abstract}
\end{abstract}

\clearpage
\setcounter{page}{1}
\hypersetup{pageanchor=true}

\input{sections/01_introduction}
\input{sections/02_preliminaries}
\input{sections/03_revealed_pair_interval}
\input{sections/04_one_sided_entropy}
\input{sections/05_geometric_rate}
\input{sections/06_rotation_boundary_overview}
\input{sections/06_global_slack}
\input{sections/06_exact_constant}
\input{sections/07_stable_pairs}
\input{sections/08_applications}
\input{sections/07_discussion}

\clearpage
\appendix
\input{appendix/B_entropy_fibers}
\input{appendix/D_marker_coupling}
\input{appendix/F_constant_certificate}
\input{appendix/G_global_slack}

\begingroup
\small
\bibliographystyle{alpha}
\bibliography{references}
\endgroup

\end{document}

%% file: macros.tex
\newcommand{\SM}{\operatorname{SM}}
\newcommand{\Stab}{\operatorname{Stab}}
\newcommand{\supp}{\operatorname{supp}}
\newcommand{\E}{\mathbb{E}}
\newcommand{\Prb}{\mathbb{P}}

\newcommand{\N}{\mathbb{N}}
\newcommand{\cS}{\mathcal{S}}
\newcommand{\cF}{\mathcal{F}}

\newcommand{\cX}{\mathcal{X}}
\newcommand{\Unif}{\operatorname{Unif}}
\newcommand{\Geom}{\operatorname{Geom}}
\newcommand{\rank}{\operatorname{rank}}
\newcommand{\Cstar}{C_{\!*}}
\newcommand{\SeriesS}{S_{\!*}}
\newcommand{\explicitbase}{3.331974}

\newcommand{\refinedbase}{3.3248}

\newcommand{\ChargeDelta}{\delta_{\mathrm{ch}}}
\newcommand{\cR}{\mathcal{R}}

\newtheorem{theorem}{Theorem}[section]
\newaliascnt{lemma}{theorem}
\newtheorem{lemma}[lemma]{Lemma}
\aliascntresetthe{lemma}
\newaliascnt{proposition}{theorem}
\newtheorem{proposition}[proposition]{Proposition}
\aliascntresetthe{proposition}
\newaliascnt{corollary}{theorem}
\newtheorem{corollary}[corollary]{Corollary}
\aliascntresetthe{corollary}
\newaliascnt{claim}{theorem}

\aliascntresetthe{claim}
\theoremstyle{definition}
\newaliascnt{definition}{theorem}
\newtheorem{definition}[definition]{Definition}
\aliascntresetthe{definition}
\newaliascnt{remark}{theorem}
\newtheorem{remark}[remark]{Remark}
\aliascntresetthe{remark}

\crefname{theorem}{Theorem}{Theorems}
\crefname{lemma}{Lemma}{Lemmas}
\crefname{proposition}{Proposition}{Propositions}
\crefname{corollary}{Corollary}{Corollaries}
\crefname{definition}{Definition}{Definitions}
\Crefname{definition}{Definition}{Definitions}
\crefname{remark}{Remark}{Remarks}
\Crefname{remark}{Remark}{Remarks}
\crefname{section}{Section}{Sections}

%% file: sections/00_abstract.tex
Stable matching pairs participants on two sides so that no pair would
prefer each other to their assigned partners. Although one stable outcome
can be found efficiently, determining how many can coexist under the same
preferences is a long-standing question of Knuth. Let \(\SM(n)\) be the
maximum number of stable matchings over all strict, complete instances
with \(n\) men and \(n\) women. We prove
\(\SM(n)<3.3248^n\) for every \(n\ge1\), improving the previous upper bound
\(3.55^n+O(1)\). We develop a one-sided entropy encoding in which a
revealed matching edge gives an oriented cut valid across all stable
completions of the revealed prefix. These cuts enclose each conditional
partner set in an interval whose width, given the target's random reveal
priority, is dominated by the sum of two independent geometric waiting
times minus one. This reduction bounds the entropy of each of the
\(n\) male partner coordinates. Local endpoint and rotation witnesses
give a fixed expected loss at each target where they occur.
A deletion argument on rotation boundaries shows that a uniformly
random stable matching has linearly many such targets in expectation, yielding a
linear improvement in the total entropy bound.

A second theorem gives the sharp bound
\(|\Stab(I)|\le2^{m/4}\), where \(m\) counts distinct pairs appearing in
stable matchings. The bound has an additional exponential penalty for
rotations of length greater than two, where rotations are the elementary
cyclic exchanges between stable matchings. Equality in the uncorrected bound holds precisely when
the rotation poset is an antichain of disjoint binary rotations covering
the men. The proof converts participant conflicts between rotations into
hypergraph matching constraints and establishes an incidence-budget
counting bound for labeled multihypergraphs with no isolated double-edge
component. Participant chains and monotone partner movement verify this
condition for the rotation hypergraph.
As a consequence of the participant-count bound, Kavitha's existing
Popular Roommates algorithm runs in \(O^*(6.9717^N)\) time on \(N\)
participants.

%% file: sections/01_introduction.tex
\section{Introduction}

Stable matching studies how to match participants on two sides according
to their preferences. Its classical settings include college admissions
and marriage, where an assignment must account not only for feasibility
but also for whether participants would prefer to change partners.
We study the one-to-one stable-marriage model: the two sides have equal
size, and every participant strictly ranks everyone on the other side.
A perfect matching assigns exactly one partner to each participant.
It is \emph{stable} if no two participants on opposite sides who are not
matched to each other both prefer one another to their assigned partners.
Such a pair is called a \emph{blocking pair}; stability rules out a
reassignment in which the two participants both obtain a preferred partner.
Gale and Shapley proved that, with strict and complete preferences, a
stable matching always exists and can be found
efficiently~\cite{GaleShapley1962}.

This classical result explains how to
obtain one stable outcome, but does not describe the space of all stable
outcomes. The same preference profile may admit a unique stable matching
or many different ones. We study the following extremal question: with
\(n\) participants on each side, how many stable matchings can a single
preference profile admit? Denote the two sides by \(M\) and \(W\),
traditionally called men and women. Write \(\Stab(I)\) for the stable
matchings of an instance \(I\), and put
\(\SM(n)=\max_I|\Stab(I)|\), where the maximum ranges over all strict,
complete instances with \(n\) participants on each side. This number
measures the choice that remains under stability and bounds the solution
space explored by algorithms that use stable-matching enumeration as a
subroutine.
Knuth posed the determination of the growth of \(\SM(n)\) in
1976~\cite{Knuth1976}. There are \(n!\) perfect matchings in total,
whereas the best known stable-matching constructions give an exponential
base about \(2.28\)~\cite{IrvingLeather1986,GusfieldIrving1989,Thurber2002}.
Karlin, Oveis Gharan, and Weber proved the first upper bound of the form
\(c^n\) for an absolute constant \(c\)~\cite{KarlinOveisGharanWeber2018}.
Their result shows that stability reduces the worst-case solution space
from factorial to exponential size. Palmer and P\'alv\"olgyi subsequently
improved the bound to
\(\SM(n)\le3.55^n+O(1)\)~\cite{PalmerPalvolgyi2021}.
A substantial gap between the exponential rates remains. Further progress
requires a finer understanding of how stability restricts combinations
of local choices, beyond estimating the number of available partners for
each participant.

Even two men and two women can admit a choice. Suppose \(u_1\) prefers
\(w_1\) to \(w_2\) and \(u_2\) prefers \(w_2\) to \(w_1\), while
\(w_1\) prefers \(u_2\) and \(w_2\) prefers \(u_1\).
Both the matching
\(\{u_1w_1,u_2w_2\}\) and the matching
\(\{u_1w_2,u_2w_1\}\) are stable.  Moving from one to the other improves both
women and hurts both men. Larger instances can contain many interacting
versions of this switch, but these switches generally cannot be chosen
independently: one may become available only after another has been
performed. The difficulty is therefore not only to count each
participant's partner choices, but to determine which choices can form
a stable matching together. The relation between local choice and global
compatibility is central to the counting problem.
Our approach is to retain participant constraints that make these
choices compatible or incompatible. For our main result, a bound in
terms of \(n\), we use fixed matching edges to constrain the entire family
of remaining stable completions. These constraints support a one-sided
entropy encoding; a global deletion argument then shows that its local
bounds cannot be simultaneously near-tight. An independent second proof
retains the participant sets of elementary exchanges. It gives a sharp
bound in terms of \emph{stable pairs}---pairs occurring in at least one
stable matching---together with an exact equality characterization.
These results improve the rate in \(n\) and determine the optimal uniform
rate in the stable-pair count \(m\).

\Needspace{8\baselineskip}
\subsection{Our results}

\begin{theorem}[Main result]\label{thm:refined-count}
For every integer \(n\ge1\),
\[
  \SM(n)<\left(\frac{2078}{625}\right)^n=3.3248^n.
\]
\end{theorem}

The proof first bounds each conditional partner support by a random
interval, giving an exponential base \(\Cstar<3.331974\).
Local witnesses and a deletion argument on rotation boundaries then show
that these interval bounds incur a linear total entropy loss, reducing
the base to \(3.3248\). Disjoint replication extends the resulting
large-instance bound to every \(n\) (\cref{sec:numerical}). The optimal
exponential rate remains open.

Our second result uses a different measure of instance size. A
\emph{stable pair} is an edge occurring in some stable matching, so its
count \(m\) measures the total supply of partner choices rather than the
number of participants. The two-by-two example above uses four stable
pairs for one binary choice. Our second theorem shows that this rate is
optimal, and characterizes when the choices combine without loss.
To state the refinement, recall that the elementary cyclic exchanges
between stable matchings are called \emph{rotations}. They have precedence
constraints: some exchanges must occur before others. These constraints
form the rotation poset \(\cR(I)\); an antichain is a set of rotations
with no precedence relation between any two of them. A rotation \(\rho\)
moves \(\ell(\rho)\ge2\) men to their next stable partners. The
\emph{excess rotation length} is
\(\operatorname{ex}(I)=\sum_{\rho\in\cR(I)}(\ell(\rho)-2)\).

\begin{theorem}[Sharp stable-pair bound]\label{thm:stable-pairs}
Every strict complete instance satisfies
\begin{equation}\label{eq:stable-pairs}
 |\Stab(I)|\le 2^{m/4}\beta^{\operatorname{ex}(I)}\le2^{m/4},
 \qquad \beta=\frac{9}{8\,2^{1/4}}<1.
\end{equation}
Equality in the uncorrected bound holds precisely when the rotation
poset is an antichain of length-two rotations whose male participant
pairs partition \(M\). For every \(t\ge1\), equality is attained with
\(n=2t\), \(m=4t\), and \(2^t\) stable matchings.
\end{theorem}

Thus \(2^{1/4}\) is the optimal uniform base for a bound \(b^m\), with
a strict exponential gain whenever the excess is linear in \(m\).
In ordinary terms, equality requires disjoint two-person exchanges
covering the men, with no precedence constraints between exchanges.
Having four available pairs per block is not by itself enough: the
blocks must also be freely combinable. The theorem strengthens the
uniform baseline \(3^{m/6}\) obtained from the participant-chain entropy
bound, although it need not improve every degree-sensitive estimate.
The proof rests on an incidence bound for labeled hypergraph matchings
(\cref{edge:lem:hyper}); participant chains and monotone partner movement
provide its application to stable marriage. The equality instances have
\(m=2n\), so sharpness in \(m\) leaves the extremal rate in \(n\) open.

The participant bound also controls completions after some edges are
prescribed. Let
\(\eta:A\to W\), for \(A\subseteq M\), be a prescription extended by at least
one stable matching, and put
\(\cS_\eta=\{\mu\in\Stab(I):\mu|_A=\eta\}\).

\begin{corollary}[Fixed-edge completions]\label{cor:refined-fiber}
If \(r=|A|<n\), then \(|\cS_\eta|<3.3248^{\,n-r}\).
If \(r=n\), a compatible prescription has exactly one completion.
\end{corollary}

Indeed, delete the fixed couples and restrict the preference lists.
Restriction injects the original completions into stable matchings of the
remaining complete instance. Deletion may introduce additional stable
matchings, but this only enlarges the family used for the upper bound.
The geometric-window construction also applies directly inside the
conditional family, giving the following bound before the global
improvement.

\begin{theorem}[One-sided geometric bound]\label{thm:stable-fiber}
For every compatible prescription \(\eta:A\to W\),
\[
  |\cS_\eta|\le \Cstar^{\,n-|A|},\qquad
  \Cstar=\exp\!\left(\sum_{k\ge1}
       \frac{2\log k}{(k+1)(k+2)}\right)<3.331974.
\]
\end{theorem}

The hereditary form records that the same local rate survives after
conditioning on prescribed matching edges. There is also an algorithmic
consequence of the improved participant count. In Popular Roommates,
on a single set of participants, a matching is sought that does
not lose a pairwise election against another matching, where each
participant votes according to its assigned partner and treats being
unmatched as worst. Kavitha's algorithm~\cite{Kavitha2025} uses
stable-matching enumeration and has running-time base \(c+2\sqrt c\)
when \(c\) bounds the stable-marriage count. Our rate gives
\(O^*(6.9717^N)\) on \(N\) participants, with polynomial factors
suppressed. The counting theorem thus improves the running-time rate
within an existing enumeration framework (\cref{sec:applications}).

\subsection{A one-sided encoding}

The local reduction turns a conditional choice set, governed by the
full preference instance, into a one-dimensional random window on a
single man's stable-partner list. The essential structural point is
that revealed edges enclose \emph{all} feasible completions, while only
the men's coordinates incur entropy charges. Here a conditional support
is simply the set of partners still possible after part of the matching
has been exposed.
Sample a uniform stable matching, assign
the men independent uniform reveal priorities, and expose partners in
increasing order. For a target \(u\),
let \(X_u\) count the partners feasible after the revealed prefix.
We construct an interval of width \(W_u\) containing this support and a
coupling such that, conditional on the target priority \(T_u=x\),
\[
 X_u\le W_u\le L_x+R_x-1,
 \qquad L_x,R_x\stackrel{\mathrm{iid}}{\sim}\Geom(x).
\]
Here \(\Geom(x)\) is the number of independent trials until the first
success, each trial succeeding with probability \(x\). The two waiting
times have a law depending only on \(x\), not on the preference instance.
Their independence is local to one target; no
independence between targets is needed. Thus the probabilistic envelope
is uniform across instances, even though the conditional supports need
not be intervals and can depend on constraints throughout the instance.

For a uniformly sampled stable matching \(\boldsymbol\mu\), the male
partner vector determines the matching and has entropy
\(\log|\Stab(I)|\): entropy measures the average information needed to
specify the random matching, using natural logarithms throughout.
The chain rule expresses this entropy as a sum of
conditional partner entropies along the reveal order, each bounded by the
logarithm of its support size. The difficulty is to infer a useful support
constraint from a revealed coordinate. If a previously revealed man is
matched to a woman \(w\) on the target's stable-partner list, her name alone
does not say whether the remaining partners lie above or below \(w\).
Palmer and P\'alv\"olgyi encode rotation ideals by the last included
rotation on each of the \(2n\) participant chains and use intersections
with earlier chains to restrict later coordinates~\cite{PalmerPalvolgyi2021}.
We instead encode the matching by its \(n\) male partners. A revealed
coordinate then fixes an entire matching edge, and the woman's preference
between her fixed partner and the target supplies the missing direction.

To see this, recall the join property of the stable-matching lattice:
giving each man the better of his partners in two stable matchings again
gives a stable matching, in which every woman receives the worse of her
two partners. Together with stability, this implies that the endpoints of
a stable pair absent from a matching have opposite preferences between
that pair and their assigned partners. Now let \((u,w)\) be a stable pair,
and suppose the revealed edge fixes \(w\) to \(p\ne u\). Her comparison of
\(p\) with \(u\) is fixed throughout the conditional family, so the partner
of \(u\) lies on the same side of \(w\) in every completion. Thus a
revealed edge induces a fiber-wide oriented cut, while only the man's
coordinate incurs an entropy charge. Validity throughout the fiber is
what makes this a bound on the conditional support, rather than just a
statement about the sampled matching. Independent reveal priorities then
give the geometric law.

For a sampled matching \(\mu\), mark the positions on \(u\)'s stable-partner
list whose owners have been revealed. A marker above \(\mu(u)\) forces
every feasible partner below it, and a marker below \(\mu(u)\) forces every
feasible partner above it. The nearest markers bracket the whole support;
a missing marker is replaced by a sentinel one position beyond the list.
For example, if \(\mu(u)=w_4\) on a seven-partner list and the owners of
\(w_2,w_6\) are revealed, every completion assigns \(u\) one of
\(w_3,w_4,w_5\). Other constraints may exclude some of these positions,
but no feasible partner can lie outside them. We call this bracket the
\emph{revealed-pair interval}. Its width \(W_u\) bounds the support size
\(X_u\) (\cref{sec:interval}); the possible difference between the two
will matter in the global refinement. Prescribed edges provide the same
cuts as edges exposed during the reveal.

Conditional on \(T_u=x\), each other position on the list is marked with
probability \(x\), independently: distinct women have distinct owners in
\(\mu\). Scan outward from \(\mu(u)\) to the first marker on either side,
extending each finite list by fresh independent Bernoulli\((x)\) bits.
Extension cannot move a first marker toward the center. The infinite
waiting times are independent \(L,R\sim\Geom(x)\), and their window width
\(K_x=L+R-1\) dominates \(W_u\) pathwise. The subtraction avoids counting
the current position twice. Convolution gives
\(\Prb[K_x=k]=kx^2(1-x)^{k-1}\), so averaging over the target priority yields
\[
  \int_0^1\E[\log K_x]\,dx
  =\sum_{k\ge1}\frac{2\log k}{(k+1)(k+2)}
  =\log\Cstar.
\]
Each male coordinate therefore costs at most \(\log\Cstar\) nats on
average, proving the unconditioned \(\Cstar^n\) bound. For a fiber
\(\cS_\eta\), reveal only the men outside \(A\). Positions owned by men
in \(A\) are deterministic markers; independently thinning each to a
Bernoulli\((x)\) marker enlarges the interval and makes the full field
iid. The same rate applies to all \(n-|A|\) remaining coordinates,
proving \cref{thm:stable-fiber}.
The interval law and this series already appear in the tangled-grid
analysis of Palmer and P\'alv\"olgyi~\cite[\S3.4]{PalmerPalvolgyi2021},
where the rate is summed over \(2n\) chain coordinates. Their final
\(3.55^n\) bound uses a further rotation-specific refinement of that
analysis. Our cut lemma makes the original geometric envelope available
directly on \(n\) male coordinates, yielding \(\Cstar^n\).

The reduction separates a model-specific structural lemma from an
instance-independent probability calculation. To reuse the argument,
one needs coordinates determining the object, ordered choice lists,
and revealed-coordinate cuts valid throughout each conditional family.
Distinct list positions must also have distinct independently revealed
owners, so that the two finite scans admit the geometric coupling.
Once these conditions hold, the entropy calculation no longer uses
preferences or rotations. Within stable marriage, the hereditary bound
under prescribed edges is an immediate use of this separation. In a
different model, the work is to establish the structural conditions,
not to recompute the window distribution.

\subsection{Recovering a global counting loss}

The geometric window is the local relaxation; the second stage measures
its unavoidable global cost. In enclosing a support by an interval and
then extending the list, we forget which positions are feasible and
where the real endpoints lie. To improve the resulting rate, we return
to the instance and show that the local bounds cannot all be nearly
tight. This does not require a better bound for every coordinate:
some coordinates may have negligible loss, provided the total expected
loss is linear. Immediately before revealing \(u\), let \(P_u\) be its
conditional partner distribution. The support size \(X_u\), interval
width \(W_u\), and infinite window \(K_u\) give three successive relaxations:
\begin{equation}\label{eq:intro-slack-ladder}
 H(P_u)\le\log X_u\le\log W_u\le\log K_u.
\end{equation}
The three losses measure nonuniformity inside the support, infeasible
partners inside the interval, and the artificial tail beyond a real list
endpoint. Their sum is \(\log K_u-H(P_u)\). Since
\(\E\log K_u=\log\Cstar\), the entropy chain gives
\begin{equation}\label{eq:intro-slack-ledger}
 n\log\Cstar-\log|\Stab(I)|
 =\E\sum_{u\in M}\bigl(\log K_u-H(P_u)\bigr).
\end{equation}
Every summand is nonnegative. Our improvement recovers a linear loss
from the last two terms alone.
These two terms have concrete local witnesses. Call a target
\emph{shallow} if its sampled partner is at most one position from an
endpoint of its stable-partner list. A short pattern of markers then
makes the infinite window strictly wider than the genuine interval.
Away from the endpoints, a rotation constraint can instead force the
support to be a singleton while the interval still contains two
positions; targets with our certificate for this event are called
\emph{extra}. In either case, averaging a bounded number of priority
comparisons and dummy bits gives at least \(\log2/12\) expected slack
(\cref{lem:local-payment}). The remaining task is global: prove that a
typical stable matching has linearly many shallow or extra targets.

We do this by deleting exchanges from a rotation boundary. Rotations
are cyclic exchanges between consecutive stable partners, with some
exchanges required to precede others. Their ideals encode stable
matchings: an ideal contains every predecessor of each of its elements.
We use the dual orientation, in which adding a rotation improves the
partners of its participating men. Rotations involving any fixed man
form a chain, and his partner never returns to an earlier value. These
participant constraints limit how much information can be lost when
rotations are deleted from an ideal.

Let \(k(D)\) count the shallow or extra targets in the matching encoded
by an ideal \(D\), and let \(L(D)\) be its maximal binary rotations.
A target outside those two classes has a last included rotation that
is binary and maximal in \(D\). Distinct members of \(L(D)\) cannot
share a man, since such rotations would be comparable. They therefore
cover at least \(n-k(D)\) men, two per rotation.
Every subset \(Q\subseteq L(D)\) can be deleted, giving a smaller ideal
\(J=D\setminus Q\). Thus a matching with few local witnesses has
many deletion choices. To turn this into a counting loss, we need an
upper bound on how many pairs \((D,Q)\) can produce the same \(J\).

For a fixed resulting ideal \(J\), draw a two-colored graph on the men.
Its in-edges are binary rotations maximal in \(J\), and its out-edges
are binary rotations minimal outside \(J\). Each man lies on at most
one edge of each color. Parallel in/out edges would swap the same two
partners twice, contradicting monotone partner movement. Hence the
graph consists of paths and even cycles of length at least four.
The original boundary \(L(D)\) is a matching in this graph: the
out-edges identify \(Q\), and then \(D=J\cup Q\). Once its uncovered
vertices are specified, every path has at most one compatible perfect
matching and each intact cycle at most two.

An ideal with \(k(D)\le k\)
offers at least \(2^{(n-k)/2}\) deletion choices. Once its at most \(k\)
uncovered vertices are specified, there are at most \(2^{n/4}\) originals
leading to the same \(J\). A deletion choice uses two men, whereas a
binary reconstruction ambiguity requires at least four. For sufficiently
small \(k/n\), the cost of specifying the uncovered vertices does not
erase this exponential difference.
Double-counting the pairs \((D,Q)\) now shows that ideals with few
chargeable targets form an exponentially small fraction of all ideals.
Thus \(\E_D k(D)\ge\alpha n\) for an absolute \(\alpha>0\) and all
sufficiently large \(n\). The local payment
(\cref{lem:local-payment}) then gives
\[
 \log|\Stab(I)|
 \le n\log\Cstar-\frac{\log2}{12}\E_D k(D)
 \le n\left(\log\Cstar-\frac{\alpha\log2}{12}\right).
\]
\Cref{sec:global-slack} makes the tail and \(\alpha\) explicit, giving
a base below \(3.3248\); replication extends the result to every size.
The gain comes from combining two kinds of information. Priority events
give a fixed expected loss at each witness, and deletion and
reconstruction show that witnesses are abundant. The argument only
averages over participants, so it requires no independence between
their losses.

\subsection{A sharp count in terms of stable pairs}

The second proof asks how efficiently a fixed supply of stable pairs
can support independent choices. It does not use the geometric bound
or its global refinement. Counting all
perfect matchings in its stable-pair graph gives an upper bound, but forgets
both preferences and rotation precedence. Eppstein's graph-counting bound
gives \(6^{m/9}\), with equality for disjoint copies of \(K_{3,3}\)
when all perfect matchings are counted~\cite[Lemma 6.2 of the full version]{Eppstein2020}.
As he observes, those perfect matchings cannot all be stable under one
preference profile. Thus the graph extremizer does not settle the
stable-matching extremal problem. A participant-chain application of
Shearer's inequality gives the stronger baseline \(3^{m/6}\), derived
in \cref{edge:prop:baseline}. To obtain
the sharp exponent, we retain not just the individual participant chains
but the sets of participants shared by each rotation.

To see the baseline, let \(d_u\) be the number of stable partners of man
\(u\). The rotations involving \(u\) form a chain of length \(d_u-1\).
Choose a uniformly random antichain of the rotation poset. Its projection
onto this chain is either empty or contains one of those rotations, so it
has at most \(d_u\) possible values. Each rotation belongs to at least two
male chains. The entropy covering inequality therefore gives
\(|\Stab(I)|\le\prod_{u\in M}\sqrt{d_u}\).
Since \(d\le3^{d/3}\) for every positive integer \(d\), and
\(\sum_u d_u=m\), the uniform rate \(3^{m/6}\) follows.
Keeping the degree profile can give a stronger bound on individual
instances; our theorem optimizes the base of a uniform bound in \(m\).

The additional information we retain is the labeled family of participant
sets of rotations. Form a hypergraph \(F\) on the men with one labeled
hyperedge for each rotation. An antichain gives a matching in \(F\),
because rotations sharing a participant are comparable. Shrinking each
hyperedge to an arbitrary pair preserves every matching and produces a
loopless multigraph \(G\). With \(Z\) counting all matchings, including
the empty one, the two reductions give
\[
 |\Stab(I)|\le Z(F)\le Z(G).
\]
Disjoint rotations can still be ordered by other precedence constraints,
so the first reduction can enlarge the family.
Parallel edges must keep their labels: different rotations are different
choices even when their selected pairs coincide. A naive bound
\(Z(G)\le2^{(v+2e)/4}\), with \(v\) vertices and \(e\) labeled edges,
fails for a component consisting of two parallel edges. That component
has three matchings, whereas the proposed bound is \(2^{3/2}<3\).
The labels are therefore essential to the counting problem.
The correct auxiliary bound is
\[
 Z(G)\le2^{(v+2e)/4}\Gamma^{q(G)},
 \qquad \Gamma=\frac{3}{2\sqrt2},
\]
where \(q(G)\) counts isolated double-edge components. Its proof is an
induction using the unmatched/matched recurrence at a minimum-degree
vertex. Deleting vertices can create exceptional components, so the
induction tracks their number in every residual graph. Equality occurs
only for components on two vertices with one, two, or three parallel edges.

The remaining task is to pay for these exceptional components using the
incidences lost in shrinking. Write \(r=|E(F)|\), and let
\(\operatorname{ex}(F)=\sum_{a\in E(F)}(|a|-2)\) count the omitted
incidences. Each touches
at most two components of \(G\): the component of the selected pair and
the component of the omitted vertex. Every double-edge component of \(G\)
must be touched unless it was already an isolated double-edge component
of \(F\). Hence \(q(G)\le2\operatorname{ex}(F)\) whenever the latter
components are absent. Substitution in the graph bound yields
\[
 Z(F)\le2^{(n+2r+\operatorname{ex}(F))/4}\beta^{\operatorname{ex}(F)}.
\]
The factor \(\beta^{\operatorname{ex}(F)}\) has a simple interpretation:
the incidence budget lost in shrinking pays for all double-edge
exceptions, with a strict surplus whenever a hyperedge has size greater
than two. This argument does not use preferences or rotation precedence.
The resulting bound (\cref{edge:lem:hyper}) applies to any labeled
multihypergraph with edges of size at least two and no isolated component
consisting of two identical size-two edges. Its budget is
\(B(F)=|V(F)|+\sum_{a\in E(F)}|a|\). It therefore bounds any solution
family that injects into such hypergraph matchings, once this incidence
budget is controlled. Both the labels and the excluded-component
condition matter: labels preserve the distinct choices, and an isolated
double edge violates the bound without its correction.

Rotation theory supplies exactly the missing hypothesis. An isolated
component consisting of two men and two binary rotations would first
swap their partners and then swap them back. No other rotation can move
these men between the two swaps. This contradicts the strictly monotone
progression through stable partners. The identity
\(m=n+\sum_\rho\ell(\rho)=n+2r+\operatorname{ex}(F)\)
then gives the stable-pair bound. The
induction and the application of rotation monotonicity are proved in
\cref{sec:stable-pairs}.

We can also follow equality through the two reductions. Because \(\beta<1\), equality forces all rotations to be binary.
The graph bound and the no-return property then force disjoint
single-edge components covering every man. Finally every subset of
rotations must be an antichain. This last condition is essential:
disjoint participant sets alone do not rule out precedence.
Independent copies of the two-by-two example at the start of the
Introduction attain equality. By contrast, a stable-pair graph made of
disjoint \(K_{2,2}\)'s need not attain equality; we give an explicit
four-by-four example with three, rather than four, stable matchings.
The theorem identifies the exact extremizers for the uniform stable-pair
base. They are sparse instances, with \(m=2n\); maximizing at a fixed
participant count can require much denser stable-pair graphs. Thus the
two extremal questions remain distinct. Optimizing the excess penalty
and describing near equality are further structural questions.

The two proofs share a specific structural restriction: a man's
rotations form a chain along which his partner never returns to an
earlier value. This rules out parallel in/out edges in the deletion
proof and isolated double-edge components in the hypergraph
application. In the first proof it limits reconstruction ambiguity;
in the second it controls the cost of shrinking hyperedges. These are
two counting uses of the same constraint on participant movement.

\subsection{Relation to prior work}

Karlin, Oveis Gharan, and Weber established the first simply exponential
upper bound through mixing posets~\cite{KarlinOveisGharanWeber2018}.
Their mixing condition requires each set of rotations to meet enough
participant chains. It guarantees an element with many predecessors and
successors, allowing the ideal count to be bounded recursively according
to whether that element is included. Our participant-count proof instead
charges information to matching coordinates and controls the loss of a
local relaxation. The classical lattice and rotation
representation~\cite{GusfieldIrving1989} remain common structural inputs.
Every finite distributive lattice has a stable-marriage
realization~\cite{GusfieldIrvingLeatherSaks1987}. A bound in \(n\) must
therefore use the cost and structure of its realization on \(n+n\)
participants, beyond the abstract ideal representation.

Palmer and P\'alv\"olgyi's random-reveal framework is the closest
predecessor~\cite{PalmerPalvolgyi2021}; entropy and random ordering are
shared tools~\cite{Shannon1948,Radhakrishnan1997}. Their final analysis
uses both paired opposite-side chains and nearby same-side chains to
improve the conditional interval. In \S5 they explicitly discuss
reducing \(2n\) coordinates to \(n\), while noting an obstruction for
general tangled grids. Our one-sided representation uses the stable-edge
comparisons available in actual matching fibers, rather than asserting
such a reduction for every tangled grid. The local contribution is the
fiber-wide cut and its finite coupling; the global contribution is to
bound, by deletion and reconstruction, how often this envelope can be
nearly tight. The classical join property supplies the stable-edge
comparison, and their interval law supplies the subsequent geometric
calculation.

Counting the stable matchings of a given instance raises a different
complexity question. Exact counting is \(\#\mathsf{P}\)-complete even
with strict complete preferences~\cite{IrvingLeather1986}. Chebolu,
Goldberg, and Martin showed that approximate counting is equivalent,
under approximation-preserving reductions, to counting independent
sets in bipartite graphs (\(\#\mathsf{BIS}\)), including in several
low-dimensional attribute models~\cite{CheboluGoldbergMartin2012}.
Our extremal bounds control the size of the family that these counting
algorithms would have to measure. Random instances behave quite
differently: when every preference list is an independent uniform
permutation, the expected number of stable matchings is asymptotic to
\(e^{-1}n\log n\)~\cite{Pittel1989}. The exponential behavior of
\(\SM(n)\) is a worst-case phenomenon.

Other work obtains exact counting or uniform sampling when the preference
profile has additional structure. Bhatnagar, Greenberg, and Randall showed
that the natural local walk on the stable-marriage lattice can mix
exponentially slowly even in restricted preference models, so the lattice
representation alone does not yield an efficient sampler~\cite{BhatnagarGreenbergRandall2008}.
Cheng and Rosenbaum subsequently
characterized the rotation posets arising from several parameterized
preference restrictions~\cite{ChengRosenbaum2020}. In the \(k\)-range model,
the Hasse diagram has pathwidth bounded as a function of \(k\), which gives
fixed-parameter algorithms for exact counting and exactly uniform sampling.
For several other constant-complexity preference models, arbitrary rotation
posets remain realizable and counting remains \(\#\mathsf{BIS}\)-complete.
These algorithms exploit restrictions on the input to compute
\(|\Stab(I)|\) or sample from the family. Our bounds apply to unrestricted
inputs and to their conditional families, giving worst-case cardinality
estimates rather than polynomial-time counting or sampling algorithms.

Prescribed edges and changes to preferences lead to a different family of
algorithmic questions. Cseh and Manlove study forced and forbidden pairs,
including optimization when stability and the edge restrictions cannot both
be met~\cite{CsehManlove2016}. Gangam, Mai, Raju, and Vazirani describe the
lattice formed by stable matchings common to two nearby instances after one
participant's list changes~\cite{GangamMaiRajuVazirani2022}. The
fixed-edge corollary here bounds the size of the exact fiber agreeing
with a compatible prescription in one fixed instance.

For the stable-pair parameter, Eppstein studies which bipartite graphs can be
the union of the stable matchings of one preference instance, including
recognition and width-parameterized algorithms~\cite{Eppstein2020}. His
\(6^{m/9}\) edge-budget bound counts all perfect matchings of such a graph
~\cite[Lemma 6.2 of the full version]{Eppstein2020}.
The stronger baseline \(\prod_u\sqrt{d_u}\le3^{m/6}\) is the chain-cover consequence
of Shearer's inequality~\cite{ChungGrahamFranklShearer1986} proved here
in \cref{edge:prop:baseline}. Our \(2^{m/4}\) theorem uses the labeled
participant sets of rotations to improve the uniform rate, and follows
equality through the reduction back to the preference instance. The
distinction is substantive even for disjoint \(K_{2,2}\) stable-pair
graphs: additional precedence can remove combinations without removing
any stable pair. The equality characterization captures precisely when
every combination survives. Degree-sensitive estimates retain additional
information and can be stronger on individual instances.

Related matching-count bounds concern regular graphs and
multigraphs~\cite{FriedlandKropMarkstrom2008} and Hosoya indices of simple
graphs~\cite{HuangShiXu2018}. We require a bound for arbitrary loopless
multigraphs, retaining labeled parallel edges and the exceptional components
created by deletion.
The subsequent hypergraph bound separates this counting step from
preferences: omitted incidences pay for the exceptions created by
shrinking. Applying the tool requires its explicit excluded-component
hypothesis, which rotation monotonicity verifies here.

Our algorithmic consequence combines the new count with the enumeration
framework of Gusfield~\cite{Gusfield1987} and the Popular Roommates
decomposition of Kavitha~\cite{Kavitha2025}.
The improved bound on the number of stable matchings reduces the
running-time base of that algorithm. A broader account of structural,
counting, and algorithmic questions in matching under preferences appears in
\cite{GusfieldIrving1989,CechlarovaCsehManlove2019}.
\Cref{sec:prelim,sec:interval,sec:entropy,sec:rate} establish the
conditional geometric bound; \cref{sec:global-slack} proves the global
improvement. \Cref{sec:stable-pairs,sec:applications} give the stable-pair
bound and algorithmic consequence. The appendices contain coupling details
and exact certificates.

%% file: sections/02_preliminaries.tex
\section{Stable matchings, fibers, and random reveals}\label{sec:prelim}

Fix a strict, complete stable-marriage instance \(I=(M,W,\succ)\) with
\(n\) men and \(n\) women.  We write
\(w\succ_u w'\) when man \(u\) prefers \(w\) to \(w'\), and
\(u\succ_w u'\) for the analogous comparison by a woman.  A perfect matching
is a bijection \(\mu:M\to W\); the partner of \(w\) is
\(\mu^{-1}(w)\).  A pair \((u,w)\) blocks \(\mu\) if
\(w\succ_u\mu(u)\) and \(u\succ_w\mu^{-1}(w)\).
The matching is \emph{stable} if it has no blocking pair, and
\(\Stab(I)\) denotes the set of stable matchings of \(I\).
A pair \((u,w)\) is a \emph{stable pair} if it belongs to some stable
matching.  The \emph{stable-partner list} of \(u\) contains all such women,
ordered from best to worst by \(u\).  We use the lattice structure of stable
matchings in the interval argument only through the join property stated
in \cref{prop:men-join}.

Revealing men's partners one at a time leaves a family of stable matchings
consistent with the exposed edges.

\begin{definition}[Stable fiber and conditional partner support]
\label{def:stable-fiber}
For \(\mu\in\Stab(I)\), a revealed set \(A\subseteq M\), and a target
\(u\notin A\), the \emph{stable fiber} and \emph{conditional partner support} are
\begin{align*}
  \cF(\mu,A)
  &=\{\nu\in\Stab(I):\nu|_A=\mu|_A\},\\
  \cX_u(\mu,A)&=\{\nu(u):\nu\in\cF(\mu,A)\}.
\end{align*}
Write \(X_u(\mu,A)=|\cX_u(\mu,A)|\) for the support size.
\end{definition}

The sampled matching \(\mu\) belongs to its fiber, so these sets are
nonempty.  The projection \(\cX_u(\mu,A)\) lists the possible partners of
the next man; its size will bound his conditional entropy.
We use the entropy chain rule and the support bound
\(H(Y)\le\log|\supp(Y)|\). For stable
matchings sampled uniformly, the male partner vector determines the matching,
and its conditional supports
are exactly the projections \(\cX_u(\mu,A)\); see
\cref{lem:entropy-chain}. All logarithms
are natural.

The support bound depends on the reveal order.  We average over this order
by assigning independent priorities
\(T_p\sim\Unif[0,1]\) to the men and sorting them increasingly.  A fixed
ordering of the names breaks ties. For a target
\(u\), the earlier men are
\(A_u(T)=\{p\in M:(T_p,p)<(T_u,u)\}\).
When analyzing one target, we fix \(T_u=x\), average over the other
priorities, and then integrate over \(x\in[0,1]\).
At fixed \(x\), the searches for earlier men will lead to geometric waiting
times.  Our convention is that, for \(0<x\le1\), \(G\sim\Geom(x)\) means
\(\Prb[G=r]=x(1-x)^{r-1}\) for \(r=1,2,\ldots\).

%% file: sections/03_revealed_pair_interval.tex
\section{The revealed-pair interval}\label{sec:interval}

A revealed edge constrains every stable completion of a prefix. If its
female endpoint is a stable partner of another man, it fixes which side
of that endpoint his partner must lie on. The nearest constraints on the
two sides enclose his conditional support. We derive this from the
classical men-better join.

\begin{proposition}[Men's join]\label{prop:men-join}
Let \(\mu\) and \(\sigma\) be stable matchings.  Give each man the partner
he prefers between his partners in \(\mu\) and \(\sigma\).  These choices
form a stable perfect matching \(\lambda\).  Every woman receives the partner
she likes less between her partners in \(\mu\) and \(\sigma\).
\end{proposition}

This is the standard join operation in the stable-matching lattice.  We use
only its participantwise formulation above; see
\cite{Knuth1976,GusfieldIrving1989}.
To extract a constraint from a revealed edge, we first compare the two
endpoints of a stable pair that is absent from the current matching.
Stability rules out mutual improvement; the join rules out mutual worsening.

\begin{lemma}[Stable-pair sidedness]\label{lem:sidedness}
Suppose \((u,w)\) is a stable pair and \(\mu\) is a stable matching not
containing it.  Exactly one of the following alternatives holds:
\begin{align*}
  &\mu(u)\succ_u w
    \quad\text{and}\quad u\succ_w\mu^{-1}(w), \\
  &w\succ_u\mu(u)
    \quad\text{and}\quad \mu^{-1}(w)\succ_w u.
\end{align*}
\end{lemma}

\begin{proof}
Choose a stable matching \(\sigma\) containing \((u,w)\).  It is impossible
that \(u\) prefers \(\mu(u)\) to \(w\) while \(w\) prefers
\(\mu^{-1}(w)\) to \(u\): the men's join of \(\mu\) and \(\sigma\)
would assign \(\mu(u)\) to \(u\), whereas the women-worse rule would assign
\(u\) to \(w\), contradicting \cref{prop:men-join}.  It is also impossible
that both \(u\) and \(w\) prefer one another to their partners in \(\mu\),
because then \((u,w)\) blocks \(\mu\).  Strict preferences exclude ties, so
only the two opposite-sided alternatives remain.
\end{proof}

Thus, once a woman's partner is fixed, her comparison with a target man
cannot change across completions.  The opposite comparison on his list
cannot change either.

\begin{corollary}[A fixed endpoint partner fixes the side]\label{cor:fixed-owner}
Let \((u,w)\) be a stable pair.  If stable matchings \(\mu,\nu\) give
\(w\) the same partner \(p\ne u\), then \(\mu(u)\) and \(\nu(u)\) lie
on the same side of \(w\) in \(u\)'s preference order.
\end{corollary}

\begin{proof}
The comparison of \(p\) and \(u\) in \(w\)'s strict order is the same in
the two matchings.  By \cref{lem:sidedness}, the comparison on \(u\)'s side
must be the opposite one in both matchings.
\end{proof}

Apply this comparison inside the stable fiber of
\cref{def:stable-fiber}. Each revealed edge gives a
one-sided constraint, and the nearest constraints on the two sides contain
all feasible partners in a single interval.  The following statement also
covers missing constraints: the indices \(0\) and \(q+1\) are sentinels,
not women.

\begin{lemma}[Revealed-pair interval]\label{lem:revealed-interval}
Fix a stable matching \(\mu\), a target man \(u\), and a revealed set
\(A\subseteq M\setminus\{u\}\).  List the stable partners of \(u\) from
best to worst as
\[
  w_1\succ_u w_2\succ_u\cdots\succ_u w_q,
  \qquad \mu(u)=w_j.
\]
Let \(a\) be the largest \(h<j\) such that \(w_h=\mu(p)\) for some
\(p\in A\), or \(a=0\) if no such index exists.  Let \(b\) be the
smallest \(h>j\) with this property, or \(b=q+1\) if none exists.  Then every
\(\nu\in\cF(\mu,A)\) satisfies
\[
  a<\rank_u(\nu(u))<b.
\]
Consequently, \(|\cX_u(\mu,A)|\le b-a-1\).
\end{lemma}

\begin{proof}
Consider a revealed index \(h\ne j\), with \(w_h=\mu(p)\) for
\(p\in A\).  Since \(\nu\in\cF(\mu,A)\), both \(\mu\) and \(\nu\)
give \(w_h\) the same partner \(p\).  Moreover \(p\ne u\), because
\(h\ne j\) and \(\mu\) is a bijection.
If \(h<j\), then \(u\) prefers \(w_h\) to \(\mu(u)\).
\Cref{cor:fixed-owner} forces \(\nu(u)\) to lie on the same, worse side of
\(w_h\), so \(\rank_u(\nu(u))>h\).  If \(h>j\), the symmetric argument
gives \(\rank_u(\nu(u))<h\).  Taking the nearest revealed index on each side
gives the strict interval.  It contains exactly \(b-a-1\) integer indices,
and the partner list has no duplicates.
\end{proof}

The interval contains the partners in every completion of the revealed
edges. We next apply this bound along a random reveal order.

%% file: sections/04_one_sided_entropy.tex
\section{The one-sided entropy encoding}\label{sec:entropy}

Apply the interval bound along a random reveal order.
Fix an instance \(I\), write \(\cS=\Stab(I)\), and choose
\(\boldsymbol\mu\) uniformly from \(\cS\).  Independently sample the priority
vector \(T\) from \cref{sec:prelim}. Immediately before revealing \(u\),
the support size is
\(X_u(\boldsymbol\mu,T)=|\cX_u(\boldsymbol\mu,A_u(T))|\).

\begin{lemma}[Entropy charged to men]\label{lem:entropy-chain}
For every fixed reveal order, the entropy chain is bounded by the sum of the
logarithms of the corresponding prefix-fiber projections.  Consequently,
\begin{equation}\label{eq:random-order-entropy}
  \log|\cS|\le \E_{\boldsymbol\mu,T}\sum_{u\in M}\log X_u.
\end{equation}
\end{lemma}

\begin{proof}
The vector \((\boldsymbol\mu(u))_{u\in M}\) determines the matching and is
uniform on \(\cS\).  The entropy chain rule therefore writes
\(\log|\cS|\) as the sum of the conditional entropies of the male partner
coordinates.  At a realized prefix, the next coordinate is supported on
exactly the partners attained by stable matchings agreeing with that prefix,
namely the projection \(\cX_u\) for the man being revealed.  Bounding conditional entropy by the
logarithm of support size proves the fixed-order inequality.  Averaging over
the independent priority order proves \eqref{eq:random-order-entropy}.
\end{proof}

It remains to bound one summand in \eqref{eq:random-order-entropy}.  Fix
\((\mu,T)\) and a target \(u\), and write its stable-partner list as
\(w_1\succ_u\cdots\succ_u w_q\), with \(\mu(u)=w_j\).
For \(h\ne j\), let \(p_h=\mu^{-1}(w_h)\).  We mark position \(h\) when
\(p_h\in A_u(T)\).  Let \(a<j<b\) be the nearest marked positions, with
sentinels \(a=0\) and \(b=q+1\) when the corresponding side has no marker.
The revealed-pair interval gives
\begin{equation}\label{eq:support-window}
  X_u(\mu,T)\le b-a-1.
\end{equation}
For the averaging step, it is more convenient to measure from the current
partner than from the list endpoints.  Let \(\Delta_u^{\mathrm L}=j-a\) and
\(\Delta_u^{\mathrm R}=b-j\) be the one-based distances from the current
partner to the first marker on the two sides, with the sentinels counted as
one position beyond the list. The window has width
\(W_u=\Delta_u^{\mathrm L}+\Delta_u^{\mathrm R}-1\), and
\eqref{eq:support-window} states \(X_u\le W_u\). These distances depend
only on which owners precede the target. Their distribution under random
priorities gives the bound on \(\E\log X_u\) in the next section;
\cref{app:marker-coupling} records the sentinel cases.

%% file: sections/05_geometric_rate.tex
\section{The geometric rate and the hereditary theorem}\label{sec:rate}

Conditional on the target's priority, the marker bits are independent:
distinct positions have distinct owners in the sampled matching. Extending
the two finite marker lists by independent tails bounds their cut distances
by geometric waiting times.

\begin{lemma}[Distinct marker sources]\label{lem:distinct-owners}
For fixed \(\mu,u\), the men
\(p_h=\mu^{-1}(w_h)\), \(h\ne j\), are pairwise distinct and none is
\(u\).
\end{lemma}

\begin{proof}
The women \(w_h\) are distinct and \(\mu^{-1}\) is a bijection, so their
matched men are distinct.  Moreover, \(p_h=u\) would imply
\(w_h=\mu(u)=w_j\), contrary to \(h\ne j\).
\end{proof}

Distinct owners let us analyze the two sides together.  Fix the target
priority at \(T_u=x\in(0,1]\).  Every position \(h\ne j\)
is marked precisely when \(T_{p_h}<x\).  By
\cref{lem:distinct-owners}, the complete left--right marker vector is iid
Bernoulli\((x)\): its entries are threshold events for distinct independent
priorities, and ties occur with probability zero.  Couple the two finite
marker lists to prefixes of independent infinite Bernoulli\((x)\) streams,
and let \(L,R\) be their first-success locations.  Extending a list cannot
move its first success toward the center, so the finite cut distances are at
most \(L,R\).

\begin{lemma}[Geometric-window domination]\label{lem:geometric-domination}
For every fixed matching \(\mu\), target \(u\), and priority
\(T_u=x\in(0,1]\), there is a coupling under which
\[
  X_u\le W_u\le L+R-1,
  \qquad L,R\stackrel{\mathrm{ind}}{\sim}\Geom(x).
\]
\end{lemma}

\begin{proof}
The common-prefix coupling just described gives
\(\Delta_u^{\mathrm L}\le L\) and
\(\Delta_u^{\mathrm R}\le R\).  Combine these inequalities with the
two-sided window bound at the end of \cref{sec:entropy}.  A pathwise
construction covering the sentinel cases appears in
\cref{app:marker-coupling}.
\end{proof}

It remains to average the logarithm of this window over the target
priority.  Put \(K_x=L+R-1\).  Convolution gives
\begin{equation}\label{eq:geometric-convolution}
  \Prb[K_x=k]=kx^2(1-x)^{k-1},\qquad k\ge1.
\end{equation}

\begin{lemma}[One-coordinate entropy rate]\label{lem:coordinate-rate}
For every stable-marriage instance and every man \(u\),
\[
  \E\log X_u\le\SeriesS,
  \qquad
  \SeriesS=\sum_{k\ge1}\frac{2\log k}{(k+1)(k+2)}.
\]
\end{lemma}

\begin{proof}
Condition on \(T_u=x\), apply \cref{lem:geometric-domination}, and then
integrate over \(x\).  Tonelli's theorem and the beta integral give
\begin{align*}
  \E\log X_u
  &\le \int_0^1\sum_{k\ge1}(\log k)kx^2(1-x)^{k-1}\,dx \\
  &=\sum_{k\ge1}\frac{2\log k}{(k+1)(k+2)}=\SeriesS.
\end{align*}
The terms are nonnegative, so Tonelli applies; the resulting series is finite
because its summand is \(O((\log k)/k^2)\).
\end{proof}

Summing over the men gives the analytic bound. For a compatible edge
prescription, the additional markers are deterministic. Thinning them to
fresh Bernoulli bits enlarges the interval, so the same rate applies to
each remaining coordinate.

\begin{proof}[Proof of \cref{thm:stable-fiber}]
Put \(U=M\setminus A\), choose \(\boldsymbol\mu\) uniformly from
\(\cS_\eta\), and reveal only the coordinates in \(U\).  The entropy chain
gives \(\log|\cS_\eta|\le\sum_{u\in U}\E\log X_u^\eta\), where
\(X_u^\eta\) is the current partner support inside the conditional family.
Fix a target priority \(x\).  Matched men in \(U\) again supply independent
Bernoulli\((x)\) markers, whereas each matched man in \(A\) supplies a
deterministic marker.  Replace every deterministic marker by a fresh
independent Bernoulli\((x)\) bit and keep the threshold bit at every other
position.  Bijectivity makes the resulting full field iid
Bernoulli\((x)\).  Since this thinning only removes cuts, its interval
contains the genuine revealed-pair interval.  The same geometric domination
therefore gives
\(\E\log X_u^\eta\le\SeriesS\) for each \(u\in U\).  Consequently,
\[
  \log|\cS_\eta|\le(n-|A|)\SeriesS,
\]
and exponentiation proves the theorem.  The coordinatewise thinning
construction and the case \(U=\varnothing\) are detailed in
\cref{app:fiber-thinning}.
\end{proof}

\begin{corollary}[Analytic bound]\label{thm:analytic}
Every \(n\)-by-\(n\) instance \(I\) satisfies
\[
  |\Stab(I)|\le \exp(n\SeriesS)=\Cstar^n.
\]
Consequently \(\SM(n)\le\Cstar^n\).
\end{corollary}

\begin{proof}
Take \(A=\varnothing\) in \cref{thm:stable-fiber} and then maximize over
instances.  For \(n=0\), both sides are one.
\end{proof}

%% file: sections/06_rotation_boundary_overview.tex
\section{Recovering slack at rotation boundaries}\label{sec:global-slack}

The geometric window gives the same upper bound for every coordinate,
regardless of the length of its partner list or the precedence constraints
among rotations. We now use these two sources of information to improve
the bound by a fixed amount per participant.

\begin{theorem}[Linear slack in the geometric domination]
\label{thm:linear-slack}
For every stable-marriage instance with \(n\ge850001\),
\[
  \log|\Stab(I)|
  \le n(\SeriesS-\ChargeDelta),
  \qquad
  \ChargeDelta=\frac{616029\log2}{196608000}.
\]
\end{theorem}

The proof has a local and a global part. Locally, a target close to a
list endpoint, or with an additional rotation constraint, contributes
at least \(\log2/12\) expected slack. Globally, an ideal with few such
targets must have many disjoint binary rotations on its boundary.
Deleting subsets of this boundary creates more choices than can be
lost when reconstructing the ideal: a deletion choice uses two men,
whereas a binary reconstruction ambiguity requires an alternating cycle
on at least four. This yields an exponential tail bound for the number
of chargeable targets and hence the required average payment.

We prove the local witnesses and the deletion bound below. The dual
rotation convention is recorded in \cref{app:rotation-dictionary}; only
the elementary tail estimates are deferred to
\cref{app:global-tail-certificate}. The final conversion from
\(\SeriesS-\ChargeDelta\) to \(\log 3.3248\), including removal of the
size threshold, is given in \cref{sec:numerical}.

%% file: sections/06_global_slack.tex
\subsection{Local witnesses and their payment}
\label{app:global-slack-proof}

Fix an instance with stable set
\(\cS\).  At a reveal node for a target
\(u\), let \(P_u\) be the conditional partner distribution, \(X_u\) its
support size, \(W_u\) the width of the revealed-pair interval, and
\(K_u\) the coupled infinite geometric window. The inequalities
\(H(P_u)\le\log X_u\le\log W_u\le\log K_u\) decompose the loss in
the fiber theorem into three nonnegative terms:
\begin{equation}\label{eq:slack-ledger}
\begin{aligned}
  n\SeriesS-\log|\cS|
  &=\E\sum_{u\in M}\bigl(\log K_u-H(P_u)\bigr),\\
  \log K_u-H(P_u)
  &=\bigl(\log X_u-H(P_u)\bigr)
    +\log\frac{W_u}{X_u}+\log\frac{K_u}{W_u}.
\end{aligned}
\end{equation}
The terms measure nonuniformity, support slack, and finite-window slack.  All
are nonnegative.  The refinement uses only the last two.
Indeed, the entropy chain rule gives
\(\log|\cS|=\E\sum_u H(P_u)\), while the infinite-stream calculation in
\cref{lem:coordinate-rate} gives \(\E\log K_u=\SeriesS\) for every target.

To lower-bound the last two terms, we distinguish targets near a list
endpoint from those with an additional rotation constraint.
Represent stable matchings by ideals \(D\) of the dual rotation poset:
reverse the usual elimination order and complement the eliminated set,
so adding rotations improves the men's partners. List the stable partners
of a man \(u\) from best to worst as
\(w_0(u),\ldots,w_{q_u-1}(u)\), and suppose that the matching of \(D\)
assigns \(w_j(u)\) to \(u\). If \(C_u\) is the chain of rotations containing
\(u\), then \(j=q_u-1-|D\cap C_u|\). Thus fixing a partner fixes the
cut of its participant chain;
\cref{app:rotation-dictionary} records the full dictionary.

\begin{definition}[Chargeable targets]\label{def:chargeable-targets}
With the dual orientation and indexing above, call \((D,u)\) \emph{shallow} when
\(\min\{j,q_u-1-j\}\le1\).  Otherwise let \(\rho(D,u)\) be the last
included rotation on the \(u\)-chain.  Call \((D,u)\) \emph{extra} when
\(\rho(D,u)\) either contains at least three men or is not maximal in \(D\).
Let \(k(D)\) count the shallow and extra targets. By definition, only
nonshallow targets are classified as extra, so these two classes are disjoint.
We call a target \emph{chargeable} if it belongs to either class.
\end{definition}

The two kinds of targets expose the two ways in which the infinite window
overcounts.  A shallow target reaches the end of its finite partner list.  An
extra target has a second revealed edge that can force the relevant rotation
cut even though the marker interval still contains two positions.  The next
lemma makes the latter witness explicit.
All expectations in this subsection include the reveal priorities and the
independent dummy Bernoulli tails used by the common-prefix coupling.

\begin{lemma}[Witness for an extra target]\label{lem:extra-witness}
For every extra \((D,u)\), there is a man \(p\), distinct from \(u\) and
from the matched man of \(w_{j+1}(u)\), such that fixing \(p\)'s partner to its
value in the matching of \(D\) forces \(\rho(D,u)\) to remain included.
Consequently, every matching in that one-coordinate fiber assigns \(u\) a
partner of index at most \(j\).
\end{lemma}

\begin{proof}
Write \(\rho=\rho(D,u)\).  If \(\rho\) contains at least three men, choose
a participant \(p\) other than \(u\) and the matched man of \(w_{j+1}(u)\).
By \cref{lem:chain-cut-forcing}, fixing \(p\)'s partner fixes the cut
of its rotation chain, so every ideal in the resulting fiber contains
\(\rho\).

Otherwise \(\rho\) has length two and is not maximal.  Choose
\(\sigma\in D\) with \(\rho<\sigma\).  The rotation \(\sigma\) does not
contain \(u\), because \(\rho\) is the last included rotation on the
\(u\)-chain.  It contains at least two men, so it has a participant \(p\)
different from the matched man of \(w_{j+1}(u)\). By
\cref{lem:chain-cut-forcing}, fixing \(p\)'s partner forces \(\sigma\)
to remain included, and ideal closure then forces \(\rho\). In either case the
cut of the \(u\)-chain cannot move past \(\rho\), which is exactly the stated
bound on the partner index.
\end{proof}

\begin{lemma}[Local payment]\label{lem:local-payment}
Conditional on the base ideal \(D\), the total expected support and
finite-window slack satisfies
\begin{equation}\label{eq:local-payment-sum}
  \E\sum_{u\in M}
  \bigl[(\log W_u-\log X_u)+(\log K_u-\log W_u)\bigr]
  \ge \frac{\log2}{12}\,k(D).
\end{equation}
\end{lemma}

\begin{proof}
Fix a target priority \(T_u=x\).  If \((D,u)\) is shallow, choose a
\emph{short} side containing at most one genuine position and call the other
side the \emph{opposite} side.  We use three events in the two independent
infinite Bernoulli streams. In the event descriptions, bit indices start
at zero; a first success at index \(r\) has geometric waiting time \(r+1\).
\begin{enumerate}[label=(\roman*)]
\item The first three short-side bits fail and the first opposite-side bit
  succeeds.  Then \(W_u\le2\), \(K_u\ge4\), so the finite-window slack is at
  least \(\log2\).  The conditional mass is \(x(1-x)^3\).
\item The first short-side success occurs at index two and the first
  opposite-side success at index zero.  Then \(W_u\le2\), \(K_u=3\), so the
  slack is at least \(\log(3/2)\).  The conditional mass is
  \(x^2(1-x)^2\).
\item The first three short-side bits fail and the first opposite-side
  success occurs at index one.  Then \(W_u\le3\), \(K_u\ge5\), so the slack
  is at least \(\log(5/3)\).  The conditional mass is \(x(1-x)^4\).
\end{enumerate}
The events are pairwise disjoint: the first two distinguish a short-side
first-success index of at least three from exactly two, and the first and third
distinguish opposite-side first-success indices zero and one.  Integrating their
payments over \(x\) gives
\begin{equation}\label{eq:three-event-payment}
 \frac{\log2}{20}+\frac{\log(3/2)}{30}
 +\frac{\log(5/3)}{30}
 \ge \frac{\log2}{12}.
\end{equation}
Indeed, the three beta integrals are respectively \(1/20,1/30,1/30\), and
the inequality follows from
\(\log(3/2)+\log(5/3)=\log(5/2)\ge\log2\).

Now suppose \((D,u)\) is extra (and hence is not shallow).  Let \(p\) be the
witness from \cref{lem:extra-witness}, and let \(p_-\) and \(p_+\) be matched
to the immediate left and right stable partners of \(u\).  The men
\(u,p_-,p_+\) are pairwise distinct; the witness \(p\) is distinct from
\(u,p_+\) but may equal \(p_-\). If \(p\ne p_-\), set \(s=p_-\);
otherwise choose any man \(s\notin\{u,p,p_+\}\). A nonshallow target
has at least two stable partners on each side of its current partner,
so \(q_u\ge5\) and hence \(n\ge5\). The required \(s\) therefore exists.
The three men \(p,s,p_+\) are distinct and different
from \(u\). The event \(T_p<x\), \(T_s<x<T_{p_+}\) has conditional
probability \(x^2(1-x)\). Both \(p\) and \(p_-\) are then revealed.
The edge of \(p\) forces the
target index to be at most \(j\), while the revealed edge of \(p_-\) forces
it to be greater than \(j-1\).  Thus \(X_u=1\).
The matched man \(p_+\) is unrevealed, so the marker interval still contains
\(w_j(u)\) and \(w_{j+1}(u)\); hence \(W_u\ge2\), and the support slack is
at least \(\log2\).

All constrained priority coordinates are distinct, so integration gives
an expected payment of \(\log2/12\), since
\(\int_0^1x^2(1-x)\,dx=1/12\).
Use \eqref{eq:three-event-payment} for a shallow target; if the target is not
shallow but is extra, use the support-gap event above.  The two classes cover
exactly the targets counted by \(k(D)\) and are disjoint. Summing proves
the lemma.
\end{proof}

\subsection{Counting ideals with few chargeable targets}

The local bound is useful only if a typical ideal has many chargeable
targets in the sense of \cref{def:chargeable-targets}. We prove this by
encoding ideals with few such targets through
deletions from their rotation boundary.  First, every uncharged target
must lie on a maximal binary rotation.
Let \(L(D)\) be the length-two rotations maximal in \(D\).  Rotations that
share a man form a chain, so the members of \(L(D)\) are pairwise disjoint
on men.  For a target that is neither shallow nor extra, the last included
rotation exists, has length two, and is maximal in \(D\), hence belongs to
\(L(D)\).  Each member of \(L(D)\) covers at most its two participating
men.  Consequently,
\begin{equation}\label{eq:length-two-cover}
  |L(D)|\ge\frac{n-k(D)}2.
\end{equation}

Each subset of this boundary can be deleted independently.  To turn these
many deletion choices into a bound on the number of original ideals, we
must control how many choices can lead to the same image.

\begin{definition}[Rotation boundary graph]\label{def:rotation-boundary-graph}
For an ideal \(J\) of the dual rotation poset, the \emph{boundary graph}
\(G_J\) is the two-colored graph on the men whose edges are labeled by
binary rotations and join their two male participants. Its
in-edges are length-two rotations maximal in \(J\), and its out-edges are
length-two rotations minimal outside \(J\).
\end{definition}

This graph controls how many
different pairs \((D,Q)\), with \(Q\subseteq L(D)\), can produce the same
deleted ideal \(J=D\setminus Q\).

\Needspace{8\baselineskip}
\begin{lemma}[Boundary graph]\label{lem:boundary-graph}
The graph \(G_J\) is simple and has maximum degree two.  At every degree-two
vertex its incident edges have different colors.  Thus every component is a
path or an even cycle of length at least four.  The number of matchings in
\(G_J\) leaving at most \(k\) vertices unmatched is at most
\[
  2^{n/4}\sum_{i=0}^k\binom ni.
\]
\end{lemma}

\begin{proof}
A participant chain contains at most one rotation maximal in \(J\) and at
most one rotation minimal outside \(J\).  This proves the degree bound and
the alternation of colors.  Suppose an in-edge \(\rho\) and an out-edge
\(\sigma\) used the same two men.  Maximality of \(\rho\) in \(J\) and
minimality of \(\sigma\) outside \(J\) make them consecutive on the
rotation chain of each of those men. Indeed, ideal closure forces
\(\rho<\sigma\). A rotation strictly between them would contradict
maximality of \(\rho\) if it belonged to \(J\), and minimality of
\(\sigma\) outside \(J\) otherwise. Thus neither man changes partners
between \(\rho\) and \(\sigma\).
A length-two rotation exchanges the two women currently matched to its two
men, so the later of \(\rho\) and \(\sigma\) would exchange the same two
women a second time.  One of the men would then return to an earlier partner, contradicting the strict
monotone movement along his participant chain.  Hence the graph is simple,
and its cycles are even and have length at least four.

Fix the set \(U\) of unmatched vertices.  Every path component of
\(G_J-U\) has at most one perfect matching, while an even cycle has at most
two.  The cycles are vertex-disjoint and use at least four vertices each, so
there are at most \(n/4\) of them.  Summing the resulting \(2^{n/4}\) bound
over the possible sets \(U\) proves the displayed estimate.
\end{proof}

Each binary rotation uses two men and offers a deletion choice, whereas
a cycle causing a binary reconstruction ambiguity uses at least four.
Double-counting ideals together with their deletion choices gives the tail
bound below.

\begin{lemma}[Boundary-deletion tail]\label{lem:boundary-tail}
If \(D\) is a uniformly random rotation ideal, then for every integer
\(0\le k\le n\),
\begin{equation}\label{eq:boundary-tail}
  \Prb[k(D)\le k]
  \le
  2^{-(n-k)/2+n/4}\sum_{i=0}^k\binom ni.
\end{equation}
\end{lemma}

\begin{proof}
Let \(\mathcal B_k=\{D:k(D)\le k\}\), and count pairs \((D,Q)\) with
\(D\in\mathcal B_k\) and \(Q\subseteq L(D)\).  By
\eqref{eq:length-two-cover}, there are at least
\(|\mathcal B_k|2^{(n-k)/2}\) pairs.  Map each pair to
\(J=D\setminus Q\).  The elements of \(Q\) are pairwise incomparable
maximal elements of \(D\), so removing any subset of them preserves the
ideal property.  If \(\rho\in L(D)\setminus Q\), no element above \(\rho\)
belongs to \(D\), and deletion cannot create one; hence \(\rho\) remains
maximal in \(J\) and gives an in-edge of \(G_J\).  If \(\rho\in Q\), every
predecessor of \(\rho\) lies in \(D\).  No such predecessor belongs to
\(Q\), because \(Q\) consists of incomparable maximal elements.  All
predecessors therefore remain in \(J\), so \(\rho\) is minimal outside
\(J\) and gives an out-edge.

The union of these boundary edges is a matching because the rotations in
\(L(D)\) are pairwise disjoint on men; by \eqref{eq:length-two-cover}, it
leaves at most \(k\) men unmatched.  For fixed \(J\), its colors uniquely
recover the deletion: the out-edges are exactly \(Q\), the in-edges are
exactly \(L(D)\setminus Q\), and then \(D=J\cup Q\).  Thus
\cref{lem:boundary-graph} bounds the number of preimages of every \(J\).
Divide by the total number of ideals to obtain \eqref{eq:boundary-tail}.
\end{proof}

The tail bound converts the local payment into a linear average loss.
We choose a rational threshold strictly inside its exponentially decaying
range so that the remaining comparison can be checked exactly.
Set \(\alpha=47/1250\), \(k=\lfloor\alpha n\rfloor\), and
\(h(t)=-t\log t-(1-t)\log(1-t)\).  The standard binomial-entropy estimate
and the exact comparison in
\cref{app:global-tail-certificate} give
\[
  \sum_{i=0}^k\binom ni\le e^{nh(\alpha)},
  \qquad
  \left(\frac14-\frac\alpha2\right)\log2-h(\alpha)
  >\frac{\log2}{50000}.
\]
Substitution in \cref{lem:boundary-tail} yields
\[
  \Prb[k(D)\le\lfloor\alpha n\rfloor]
  \le \exp\!\left(-\frac{n\log2}{50000}\right)<2^{-16}
\]
for \(n\ge850001\).  On the complementary event, integrality gives
\(k(D)>\alpha n\).  We have proved the following average bound.

\begin{lemma}[Linear average charge]\label{lem:average-charge}
For every \(n\ge850001\),
\begin{equation}\label{eq:average-charge}
  \E_D k(D)>\frac{616029}{16384000}\,n.
\end{equation}
\end{lemma}

\begin{proof}
The preceding tail estimate gives
\[
  \E_D k(D)>(1-2^{-16})\alpha n
  =\frac{616029}{16384000}\,n.
\]
\end{proof}

Combining the entropy identity with the local payment proves the theorem.

\begin{proof}[Proof of \cref{thm:linear-slack}]
Under the rotation-ideal bijection, a uniform stable matching gives a uniform
ideal \(D\).  Drop the nonuniformity term from \eqref{eq:slack-ledger}, apply
\cref{lem:local-payment}, and average \cref{lem:average-charge}.  This gives
\[
  n\SeriesS-\log|\Stab(I)|
  >\frac{\log2}{12}\frac{616029}{16384000}\,n
  =\ChargeDelta n,
\]
which is stronger than the displayed weak inequality.
\end{proof}

%% file: sections/06_exact_constant.tex
\subsection{Exact evaluation and removal of the size threshold}\label{sec:numerical}

The structural argument gives an exponent for sufficiently large instances.
Two steps turn it into the stated bound for every size: an exact numerical
comparison, followed by replication.  The numerical step also evaluates the
unrefined geometric rate used in the hereditary theorem.

\begin{proposition}[Evaluation of the rates]\label{prop:constant}
\begin{equation}\label{eq:rate-comparisons}
  \Cstar<\explicitbase,\qquad
  \exp(\SeriesS-\ChargeDelta)<\refinedbase.
\end{equation}
\end{proposition}
\begin{proof}
Abel summation, a telescoping tail, and positive logarithm expansions reduce both
comparisons to strict rational inequalities. The complete calculation is in
\cref{app:constant}.
\end{proof}

The size threshold costs nothing in the final bound.  A small instance
violating it could be replicated into arbitrarily large instances with
the same exponential rate, as the following standard argument shows.

\begin{lemma}[Replication]\label{lem:replication}
If \(c>1\) and \(\SM(N)<c^N\) for every \(N\ge N_0\), then
\(\SM(n)<c^n\) for every \(n\ge1\).
\end{lemma}
\begin{proof}
Fix an instance \(I\) of size \(n+n\), with \(s\) stable matchings.
Take \(t\) disjoint copies, putting all within-copy partners above all
outside partners. Every independent selection of stable matchings in
the copies is stable in the enlarged complete instance: no outside pair
can block, and no within-copy pair blocks its selected matching.
Thus \(s^t\le\SM(tn)\). Choose \(t\) with \(tn\ge N_0\).
Then \(s^t<c^{tn}\), and taking \(t\)-th roots gives \(s<c^n\).
\end{proof}

\begin{proof}[Proof of \cref{thm:refined-count}]
For \(n\ge850001\), \cref{thm:linear-slack} and the second comparison in
\eqref{eq:rate-comparisons} give
\(\SM(n)<(2078/625)^n\). Apply \cref{lem:replication}.
The first comparison also supplies the stated numerical value of the
geometric bound in \cref{thm:stable-fiber}.
\end{proof}

Finally, the refined bound passes to prescribed-edge completions by an
injection into a smaller instance.

\begin{proof}[Proof of \cref{cor:refined-fiber}]
Delete the \(r\) prescribed couples and restrict the strict complete
preference lists to the remaining \(n-r\) men and women. Every stable
completion restricts to a stable matching of this smaller instance:
any blocking pair there would also block the original completion.
The restriction map is injective because all deleted edges are fixed.
If \(n-r\ge1\), apply \cref{thm:refined-count}; if \(n=r\), the prescribed
edges already determine the matching.
\end{proof}

%% file: sections/07_stable_pairs.tex
\section{Counting by stable pairs}\label{sec:stable-pairs}

We turn from a bound per participant to the sharp bound per stable pair
in \cref{thm:stable-pairs}.  The proof does not use the preceding entropy
improvement.  Instead, it retains participant conflicts between rotations,
bounds the resulting hypergraph matchings, and uses monotone partner movement
to exclude the exceptional components. The argument separates into a
general counting theorem and a model-specific representation: the
multigraph and hypergraph lemmas use only labeled edges and incidences;
the application in \cref{edge:sec:application} uses rotation theory to
verify their hypotheses and identify the incidence budget with \(m\).
Write \(d_u\) for the number
of stable partners of participant \(u\), and \(m\) for the number of distinct
stable pairs.

\subsection{Participant chains and a baseline}

We use standard rotation theory as reviewed in
\cite[\S4]{KarlinOveisGharanWeber2018} and \cite[\S2]{Eppstein2020}.
Stable matchings correspond bijectively to ideals of the rotation poset.
For a participant \(u\) with \(d_u\) stable partners, the rotations involving
\(u\) form a chain of length \(d_u-1\). Eliminating all rotations in a linear
extension moves each man's partner strictly downward through his stable
partners. A rotation has length at least two; a binary rotation swaps the
current partners of its two men.
Summing the chain lengths over the men gives
\begin{equation}\label{edge:eq:incidences}
 m=\sum_{u\in M} d_u
   =n+\sum_{\rho\in\cR(I)}\ell(\rho).
\end{equation}
For any finite poset, an ideal is uniquely determined by its maximal
elements, and every antichain generates an ideal. Thus the number of stable
matchings is also the number of antichains of \(\cR(I)\).  Covering these
antichains by participant chains gives a useful baseline, but not yet the
sharp stable-pair exponent.

\begin{proposition}[Participant-chain bound]\label{edge:prop:baseline}
For either side \(V\in\{M,W\}\),
\[
 |\Stab(I)|\le\prod_{u\in V}\sqrt{d_u}\le 3^{m/6}.
\]
\end{proposition}
\begin{proof}
Choose a uniformly random antichain \(A\) of the rotation poset and regard
it as a zero-one vector indexed by rotations. For each \(u\in V\), let
\(C_u\) be the chain of rotations involving \(u\). Its projection has at most
\(d_u\) possible values: the empty set or one of its \(d_u-1\) elements.
Every rotation coordinate occurs in at least two chains. Shearer's
inequality~\cite{ChungGrahamFranklShearer1986} therefore gives
\[
 \log|\Stab(I)|=H(A)\le\frac12\sum_{u\in V}H(A|_{C_u})
 \le\frac12\sum_{u\in V}\log d_u.
\]
Here \(A|_{C_u}\) is the restriction of the zero-one vector to \(C_u\).
For integers \(d\ge1\), \(d\le3^{d/3}\): check \(d=1,2,3\), then use
\((d+1)/d\le4/3<3^{1/3}\) for \(d\ge3\).
Finally \(\sum_{u\in V}d_u=m\).
\end{proof}

\subsection{A multigraph bound with exceptional components}

An antichain of rotations uses disjoint sets of men and therefore gives
a hypergraph matching. We bound these matchings by shrinking each hyperedge
to a pair and applying a multigraph estimate.
Related matching-count bounds treat regular multigraphs
\cite{FriedlandKropMarkstrom2008} and simple graphs
\cite{HuangShiXu2018}. We use the following self-contained induction for
arbitrary loopless multigraphs, retaining the exceptional components
created by vertex deletion, even when they are absent from the original graph.
All multigraphs in this section are finite and loopless. Parallel edges
are distinct labeled objects. The number \(Z(G)\) counts \emph{all}
matchings, including the empty matching. Write \(v=|V(G)|\), let \(e\) count
edges with multiplicity, and let \(q(G)\) count components consisting of
exactly two vertices joined by exactly two edges. Set
\(\Gamma=3/(2\sqrt2)>1\); the ratio \(\Gamma/\sqrt2=3/4\)
will control the induction estimates.

\begin{lemma}[Multigraph matching bound]\label{edge:lem:graph}
Every such multigraph satisfies
\begin{equation}\label{edge:eq:graph}
 Z(G)\le 2^{(v+2e)/4}\Gamma^{q(G)}.
\end{equation}
Equality holds exactly when every component consists of two vertices joined
by one, two, or three parallel edges. The empty graph is included.
\end{lemma}
\begin{proof}
Induct on \(v\). Both sides multiply over components, so it suffices to
handle connected graphs. One isolated vertex gives strict inequality.
A two-vertex component with \(k\ge1\) edges has \(Z=k+1\).
For \(k=1,3\) the uncorrected bound is exact, and for \(k=2\) the factor
\(\Gamma\) makes it exact. For \(k\ge4\), strictness follows from equality at
\(k=3\) and
\((k+2)/(k+1)\le5/4<\sqrt2\).

Suppose now that \(G\) is connected and \(v\ge3\), so \(q(G)=0\).
Choose \(x\) with minimum weighted degree \(d\). For a neighbor \(y\), put
\(D=\deg(y)\ge d\) and let \(a=a_{xy}\) be the multiplicity of \(xy\).
The exact recurrence is
\begin{equation}\label{edge:eq:recurrence}
 Z(G)=Z(G-x)+\sum_{y\sim x} a_{xy}Z(G-x-y).
\end{equation}
Let \(q_x=q(G-x)\) and \(q_{xy}=q(G-x-y)\). Every double-edge component
created by a deletion has an edge to the deleted set in \(G\), since \(G\)
was connected. Different new components use distinct crossing edges. Hence
\begin{equation}\label{edge:eq:qcounts}
 q_x\le d,\qquad q_{xy}\le d+D-2a=|\delta(\{x,y\})|.
\end{equation}
The number of edges \emph{deleted} in the second graph is \(d+D-a\).

Applying induction in \eqref{edge:eq:recurrence} and dividing by
\(2^{(v+2e)/4}\), the unmatched term is at most
\begin{equation}\label{edge:eq:unmatched}
 U=2^{-1/4-d/2}\Gamma^{q_x},
\end{equation}
and the contribution of neighbor \(y\) is at most
\begin{equation}\label{edge:eq:matched}
 T_y=a\,2^{-1/2-(d+D-a)/2}\Gamma^{q_{xy}}.
\end{equation}
It suffices to show \(U+\sum_yT_y<1\). We distinguish the possible
minimum degrees.

\paragraph{Case \(d=1\).}
There is one neighbor, with \(a=1\) and \(D\ge2\).
If \(D=2\), then \(q_x=0\): a new component must contain \(y\), whose
remaining degree is one. Also \(q_{xy}\le1\), giving
\[
 U+T_y\le2^{-3/4}+\frac38<\frac58+\frac38=1.
\]
If \(D\ge3\), then \(q_x\le1\).
The upper bound
\(2^{-1/2-D/2}\Gamma^{D-1}\) for \(T_y\) decreases with \(D\) by ratio
\(3/4\); its value at \(D=3\) is \(9/32\). Therefore
\[
 U+T_y\le2^{-3/4}\Gamma+\frac9{32}
 <\frac23+\frac9{32}<1.
\]

\paragraph{Case \(d=2\), with two neighbors.}
Both incident edges have multiplicity one. Let \(t\in\{0,1,2\}\) be the
number of neighbors of weighted degree at least three. A degree-two
neighbor has degree one in \(G-x\), so \(q_x\le t\).
For \(D=2\), \eqref{edge:eq:qcounts}--\eqref{edge:eq:matched} give
\(T_y\le\Gamma^2/4=9/32\).
For \(D\ge3\), they give
\[
 T_y\le2^{-1/2-(D+1)/2}\Gamma^D\le\frac{27}{128},
\]
again by the ratio \(3/4\).
The three sums are bounded as follows:
\[
\begin{array}{ccl}
t=0:&2^{-5/4}+9/16&<7/16+9/16=1,\\
t=1:&2^{-5/4}\Gamma+63/128&<1/2+63/128<1,\\
t=2:&2^{-5/4}\Gamma^2+54/128&<1/2+54/128<1.
\end{array}
\]

\paragraph{Case \(d=2\), with one neighbor.}
Here \(a=2\), \(D\ge3\), and \(q_x\le1\).
The bound for \(T_y\) decreases with \(D\) and equals \(\Gamma/2\) at \(D=3\).
Thus
\[
 U+T_y\le2^{-5/4}\Gamma+\frac{\Gamma}{2}
 <\frac{15}{32}+\frac{17}{32}=1.
\]
The strict comparisons follow respectively from
\(32^4<5^4\,2^{11}\) and \(24^2<2\cdot17^2\).

\paragraph{Case \(d\ge3\).}
By \eqref{edge:eq:qcounts}, the coefficient per labeled \(xy\)-edge is at most
\[
 f(D,a)=2^{-1/2-(d+D-a)/2}\Gamma^{d+D-2a}.
\]
For fixed \(d\), this decreases with \(D\) by ratio \(3/4\) and increases
with \(a\) by ratio \(\sqrt2/\Gamma^2>1\).
If \(x\) has at least two neighbors, \(a\le d-1\) and \(D\ge d\); summing
over its \(d\) labeled incident edges gives
\begin{equation}\label{edge:eq:highdegree}
 U+\sum_{y\sim x}T_y
 \le 2^{-1/4}(3/4)^d+d\,2^{-(d+2)/2}\Gamma^2.
\end{equation}
If \(x\) has one neighbor, then \(a=d\) and \(D\ge d+1\), since \(v\ge3\).
The second term can then use \(\Gamma\) in place of \(\Gamma^2\), so
\eqref{edge:eq:highdegree} still applies.
Both terms decrease for integer \(d\ge3\); for the second use
\((d+1)/(d\sqrt2)\le4/(3\sqrt2)<1\).
At \(d=3\) they satisfy
\[
 2^{-1/4}\frac{27}{64}<\frac9{25},\qquad
 3\,2^{-5/2}\Gamma^2=\frac{27}{32\sqrt2}<\frac35.
\]
These follow from \(75^4<2\cdot64^4\) and \(135^2<2\cdot96^2\).
Their sum is less than \(24/25<1\).

Every connected graph on at least three vertices is therefore strict.
Together with the small components and multiplicativity, this proves both
the inequality and its equality characterization.
\end{proof}

\subsection{Shrinking hyperedges}

We now transfer the graph estimate to hyperedges.  Shrinking preserves
every matching but can create the exceptional double-edge components of
\cref{edge:lem:graph}.  The omitted incidences will pay for their correction
factors, leaving a strict gain for every incidence beyond two per edge.

\begin{definition}[Labeled multihypergraph matchings]\label{def:labeled-hypergraph}
A labeled multihypergraph \(F\) consists of \(n\) vertices and \(r\) labeled
edges, each an ordinary subset of size at least two. Distinct labels may
represent the same subset. Matchings are sets of labels whose subsets are
pairwise disjoint. Components are defined by connectivity through
hyperedges, with isolated vertices allowed.
As for multigraphs, \(Z(F)\) counts all matchings, including the empty one.
\end{definition}

\begin{lemma}[Incidence bound for hypergraph matchings]\label{edge:lem:hyper}
Suppose \(F\) has no isolated component consisting of two identical
size-two edges. Put
\[
 \operatorname{ex}(F)=\sum_{a\in E(F)}(|a|-2),\qquad
 B(F)=n+\sum_{a\in E(F)}|a|=n+2r+\operatorname{ex}(F).
\]
Then
\begin{equation}\label{edge:eq:hyper}
 Z(F)\le 2^{B(F)/4}\beta^{\operatorname{ex}(F)}.
\end{equation}
\end{lemma}
\begin{proof}
For each labeled edge \(a\), choose any pair \(p(a)\subseteq a\).
Retain every label and form a multigraph \(G\) with these pairs on the same
vertex set. An \(F\)-matching remains a \(G\)-matching. Its label set is
unchanged, so distinct matchings remain distinct even when selected pairs
coincide. Thus \(Z(F)\le Z(G)\).

There are exactly \(\operatorname{ex}(F)\) omitted incidences \((a,w)\), with \(w\in a\setminus
p(a)\). Such an incidence touches the component of \(G\) containing \(p(a)\)
and the component containing \(w\), which may be the same.
It therefore touches at most two double-edge components.
Every double-edge component \(C\) of \(G\) is touched by an omitted
incidence. Indeed, if none touched \(C\), its two edge labels could not
have omitted vertices, so both original hyperedges would be binary.
No other hyperedge could intersect \(C\): a selected pair outside \(C\)
would make the intersection an omitted incidence, while a selected pair
inside \(C\) would add a third edge. These two binary edges would form an
isolated component of \(F\), contrary to the assumption. Consequently
\[
 q(G)\le2\operatorname{ex}(F).
\]
Applying Lemma~\ref{edge:lem:graph}, and using \(\Gamma>1\), yields
\begin{align*}
 Z(F)&\le2^{(n+2r)/4}\Gamma^{q(G)}
       \le2^{(n+2r)/4}\Gamma^{2\operatorname{ex}(F)}\\
     &=2^{B(F)/4}\left(\frac{\Gamma^2}{2^{1/4}}\right)^{\operatorname{ex}(F)}.
\end{align*}
Since \(\Gamma^2/2^{1/4}=\beta\) and
\(\beta^4=6561/8192<1\), this proves the claim.
\end{proof}

An isolated double edge has three matchings, exceeding \(2^{6/4}\), so
the excluded-component hypothesis is necessary. The argument permits
overlapping omitted incidences: it uses only the bound of two exceptional
components touched by each incidence.

\subsection{Application to stable marriage}\label{edge:sec:application}

The hypergraph bound is independent of stable marriage.  To apply it here,
we need only connect antichains to matchings, identify the incidence budget,
and rule out the forbidden isolated component.  The last step is where
monotone movement through stable partners enters.  Following equality
through the same steps will also give the classification.

\begin{proof}[Proof of Theorem~\ref{thm:stable-pairs}]
Form the labeled rotation hypergraph \(F\) of \cref{def:labeled-hypergraph}
on \(M\), with one edge for
each rotation, consisting of its male participants. Two rotations sharing
a man are comparable, so an antichain yields disjoint hyperedges.
Together with the ideal--antichain bijection, this gives
\begin{equation}\label{edge:eq:injection}
 |\Stab(I)|=\#\{\text{antichains of }\cR(I)\}\le Z(F).
\end{equation}
Precedence between rotations with disjoint participants can make this
inequality strict.

In fact \(F\) has no isolated component on two men with two or more
binary rotations. Otherwise take the first two of those rotations in a
linear extension. The first swaps these men's current partners.
No intervening rotation can change either partner without involving that
man, and the component assumption leaves no such intervening rotation.
The second rotation swaps the same partners back, contradicting strict
monotonicity along a man's stable partners. External precedence constraints
do not change this argument.
In particular, Lemma~\ref{edge:lem:hyper} applies. Identity
\eqref{edge:eq:incidences} identifies its \(B(F)\) with \(m\) and its \(\operatorname{ex}(F)\) with
\(\operatorname{ex}(I)\), proving \eqref{eq:stable-pairs}.

For equality in \(|\Stab(I)|\le2^{m/4}\), we must have \(\operatorname{ex}(I)=0\), since
\(\beta<1\). The rotation hypergraph is then a multigraph.
The previous paragraph excludes its isolated double and triple edges.
Lemma~\ref{edge:lem:graph} forces it to consist entirely of single-edge
components covering all men; an isolated vertex would be strict.
There are \(r=n/2\) rotations and every subset is a hypergraph matching.
Equality in \eqref{edge:eq:injection} requires every subset to be an antichain,
so the rotation poset itself is an antichain.
Conversely, an antichain of binary rotations covering the men has \(2^r\)
ideals, and \(m=n+2r=2n\), giving equality.
Their female participant sets are also disjoint, since sharing a woman
would imply comparability, and hence cover the women.

For sharpness, use \(t\) blocks of two men and two women. Within each block
the orders are
\[
\begin{array}{ll}
u_0:w_0>w_1,&u_1:w_1>w_0,\\
w_0:u_1>u_0,&w_1:u_0>u_1.
\end{array}
\]
Place all internal partners before all external partners and complete the
lists arbitrarily. If a perfect matching had an external pair, some block
would have fewer than two internal pairs. That block would contain both
a man and a woman matched externally, who would block with each other.
Thus no stable matching uses external pairs. Both internal perfect
matchings are stable, and any selection across blocks is stable.
Therefore \(n=2t\), \(m=4t\), and \(|\Stab(I)|=2^t\), ruling out every
uniform base smaller than \(2^{1/4}\).
\end{proof}

\begin{remark}[The stable-pair graph alone does not force equality]
The antichain condition cannot be replaced merely by requiring the
stable-pair graph to be a disjoint union of \(K_{2,2}\)'s.
Here is a strict, complete four-by-four example, with labels \(0,1,2,3\);
each row is in decreasing preference order:
\[
\begin{array}{c|c|c}
i&\text{man }i&\text{woman }i\\\midrule
0&0,2,1,3&1,0,2,3\\
1&1,0,2,3&0,1,2,3\\
2&2,3,0,1&3,0,2,1\\
3&3,2,0,1&2,3,0,1
\end{array}
\]
Each of the two blocks supplies all four internal stable edges, but only the
partner vectors
\((0,1,2,3)\), \((0,1,3,2)\), and \((1,0,3,2)\) are stable.
The missing combination \((1,0,2,3)\) is blocked by man \(0\) and woman \(2\).
Thus \(m=8\) and \(|\Stab(I)|=3<4\). Equality requires that every block
combination be stable as well.
\end{remark}

%% file: sections/08_applications.tex
\section{An application to Popular Roommates}\label{sec:applications}

The participant-count bound improves an existing enumeration algorithm
for Popular Roommates.  We use \(N\) for the total number of vertices of a roommates instance,
and \(c=2078/625\). Preferences are strict over acceptable neighbors;
every acceptable partner is preferred to being unmatched.
A matching is popular if, against every other matching, the number of
vertices preferring the other matching is at most the number preferring
the current matching; indifferent vertices abstain.

\begin{corollary}\label{cor:popular}
Popular Roommates on \(N\) vertices can be solved in time
\(O^*(6.9717^N)\).
\end{corollary}

This is a consequence of \cref{thm:refined-count} and Kavitha's
algorithm~\cite[Theorem 1 and Sections 3.3--3.4]{Kavitha2025}.
The counting theorem is stated for complete bipartite instances. We first
extend its enumeration bound to incomplete lists, then account for the
sizes of the two subproblems in Kavitha's decomposition.
For the incomplete-list step, we use the fact that all stable matchings
in a strict incomplete bipartite instance match
the same vertices. For completeness, suppose \(x\) is unmatched in
\(\mu\) but matched in \(\nu\). Follow the alternating component of
\(\mu\cup\nu\) starting at \(x\). Stability of \(\mu\) forces the next
vertex to have a \(\mu\)-partner whom it prefers to \(x\).
Stability of \(\nu\) then forces that partner to have a preferred
\(\nu\)-partner. Repeating forces an endless alternating continuation,
impossible in the finite path starting at a degree-one vertex.
Interchanging \(\mu,\nu\) proves the assertion.

Find one stable matching by deferred acceptance; its matched vertices
give the fixed matched sets. Let these sets have \(k\) vertices on each side. Restrict to
them and append unacceptable partners below acceptable ones.
Every old stable matching remains perfect and stable in this complete
instance: an added edge is worse for both endpoints than their assigned
acceptable partners. Restriction is injective. There are therefore fewer
than \(c^k\) old matchings for \(k\ge1\), and one for \(k=0\).
Moreover, complete-instance stable matchings can be enumerated in
output-polynomial time~\cite{Gusfield1987}; filtering for acceptable
edges and stability in the original instance enumerates all old
matchings within \(O^*(c^k)\) time. Additional completions do not hurt
this bound, since their total number is also bounded by \(\SM(k)\).

The two parts of Kavitha's decomposition require different bipartite
sizes. The algorithm ranges over
subsets \(U\) with \(|U|=i\).
The stable-roommates enumeration on \(U\) uses a doubled bipartite
instance with \(i\) vertices on each side. A roommates matching maps
injectively to its two oriented copies. A blocking bipartite edge
would give a blocking roommates edge; enumerating and filtering costs
\(O^*(c^i)\).

For the remaining \(t=N-i\) vertices, Kavitha's sign-witness
enumeration~\cite[Lemma 4]{Kavitha2025} uses at most \(2^t\) sign vectors.
A nonempty class has \(t/2\) vertices on each side of its induced
bipartite instance. The stability-preserving injection and polynomial
test in that lemma, together with the incomplete-list reduction above,
give \(O^*(2^t c^{t/2})\) time. Odd \(t\) contributes no perfect
matching; retaining these terms in an upper bound is harmless.
Witness classes need not be disjoint, since only an upper bound is
used. The decomposition and polynomial popularity test thus give
\[
 O^*\!\left(\sum_{i=0}^N\binom Ni
       c^i(2\sqrt c)^{N-i}\right)
 =O^*((c+2\sqrt c)^N).
\]
Finally, let \(q=69717/10000\). Since \(q-c=36469/10000>0\) and
\((q-c)^2-4c=67961/100000000>0\), we have
\(c+2\sqrt c<q=6.9717\), proving \cref{cor:popular}.

%% file: sections/07_discussion.tex
\section{Conclusion}\label{sec:discussion}

Revealed stable edges enclose conditional partner supports in ordered
intervals that admit a geometric bound on their width. The resulting
one-sided entropy estimate improves the participant-count rate, and
rotation-boundary deletion recovers a further linear entropy loss.
The stable-pair theorem uses the same participant-chain and no-return
constraints to apply a general incidence bound for hypergraph matchings.
In that bound, the incidences omitted when hyperedges are shrunk to pairs
control the exceptional components created by the reduction.

The sharp stable-pair bound does not determine the participant-count
growth constant: its sparse extremizers need not maximize the count at
fixed \(n\). The hypergraph relaxation discards precedence between disjoint
rotations. Recovering these constraints while retaining their realization
cost is one possible route to a stronger participant bound. A separate
question is how close a near-extremal instance must be to an antichain of
disjoint binary rotations covering the men.

%% file: appendix/B_entropy_fibers.tex
\section{Hereditary fibers and marker thinning}\label{app:fiber-thinning}

We give the coordinatewise coupling used in the hereditary part of
\cref{thm:stable-fiber}.  The ordinary finite entropy chain is already proved
in \cref{lem:entropy-chain}; the only additional issue is that edges fixed in
advance produce deterministic markers rather than random-priority markers.
Let \(A\subseteq M\), put \(U=M\setminus A\), and suppose that
\(\cS_\eta\ne\varnothing\).  Choose \(\boldsymbol\mu\) uniformly from
\(\cS_\eta\) and reveal the coordinates in \(U\) in an independent random
priority order.  Applying the entropy chain to these coordinates gives
\begin{equation}\label{eq:fiber-entropy}
  \log|\cS_\eta|
  \le \sum_{u\in U}\E\log X_u^\eta,
\end{equation}
where \(X_u^\eta\) is the size of the partner support among stable matchings agreeing
with \(\eta\) on \(A\) and with the sampled matching on the earlier
coordinates of \(U\).

Fix a sampled matching \(\mu\), a target \(u\in U\), and a target priority
\(x\in(0,1]\).  Write the stable partners of \(u\) as
\(w_1\succ_u\cdots\succ_u w_q\), with \(\mu(u)=w_j\), and for
\(h\ne j\) write \(p_h=\mu^{-1}(w_h)\).  The genuine marker at position
\(h\) is
\[
  Z_h=
  \begin{cases}
    1,&p_h\in A,\\
    \mathbf1[T_{p_h}<x],&p_h\in U.
  \end{cases}
\]
The matched men \(p_h\) are distinct and different from \(u\).  For every
position with \(p_h\in A\), introduce a fresh independent
Bernoulli\((x)\) bit \(D_h\), and
define
\[
  Y_h=
  \begin{cases}
    D_h,&p_h\in A,\\
    \mathbf1[T_{p_h}<x],&p_h\in U.
  \end{cases}
\]
Then \((Y_h)_{h\ne j}\) is iid Bernoulli\((x)\), and
\(Y_h\le Z_h\) coordinatewise.  Passing from \(Z\) to \(Y\) only removes
cuts.  Its nearest left marker can therefore only move away from the center,
and its nearest right marker can only do the same.  The interval produced by
\(Y\) contains the genuine revealed-pair interval.

Apply the common-prefix coupling of \cref{app:marker-coupling} to \(Y\).
At every fixed \(x\),
\[
  X_u^\eta\le L+R-1,
  \qquad L,R\stackrel{\mathrm{ind}}{\sim}\Geom(x).
\]
The calculation of \cref{lem:coordinate-rate} therefore gives
\(\E\log X_u^\eta\le\SeriesS\).  Substitution into
\eqref{eq:fiber-entropy} proves
\(\log|\cS_\eta|\le|U|\SeriesS\).
If \(U=\varnothing\), the prescribed male partner vector determines at most
one matching.  Nonemptiness gives
\(|\cS_\eta|=1=\Cstar^0\), completing the boundary case.

%% file: appendix/D_marker_coupling.tex
\section{Marker windows and the common-prefix coupling}\label{app:marker-coupling}

We prove \cref{lem:geometric-domination} by realizing the finite marker
lists as prefixes of infinite Bernoulli streams. The endpoint sentinels
give the following finite waiting times.
For a zero-one list \(B=(B_1,\ldots,B_m)\), define
\[
  \tau(B)=\min\bigl(\{r\in[m]:B_r=1\}\cup\{m+1\}\bigr).
\]
Thus \(\tau(B)\ge1\), even for an empty list.  It equals the position
of the first marker when one exists, and otherwise equals the sentinel
position \(m+1\).

Fix a stable-partner list \(w_1,\ldots,w_q\) with center \(j\).  The left
list has length \(j-1\) and scans indices \(j-1,j-2,\ldots,1\).  If its first
marker is at distance \(r\), then the nearest lower marker is \(a=j-r\), so
\(j-a=r=\tau(B^{\mathrm L})\).  If it has no marker, \(a=0\) and
\(j-a=j=(j-1)+1=\tau(B^{\mathrm L})\). The right list has length
\(q-j\), and the identical argument gives \(b-j=\tau(B^{\mathrm R})\).
Consequently,
\[
  b-a-1=\tau(B^{\mathrm L})+\tau(B^{\mathrm R})-1.
\]
This single calculation covers all four combinations of a present or absent
marker on the two sides.

Appending extra entries never decreases \(\tau\): if the old list
already has a marker, its first marker is unchanged; otherwise the first
new marker has position at least \(m+1=\tau(B)\). This lets us extend
finite lists without decreasing their waiting times. Fix \(x\in(0,1]\).
On \(\Omega_x=\{0,1\}^{\N}\times\{0,1\}^{\N}\), take two independent
iid Bernoulli\((x)\) streams
\(Y^{\mathrm L},Y^{\mathrm R}\).  Their finite prefixes of lengths
\(j-1\) and \(q-j\) have exactly the same complete joint law as the genuine
marker lists: the corresponding matched men are distinct, so their priority
threshold events are independent Bernoulli\((x)\) bits.  We may therefore
realize the genuine lists as those prefixes and regard the remaining
coordinates as fresh dummy tails.
Define the one-based first-success locations
\[
  L=\min\{r\ge1:Y^{\mathrm L}_r=1\},
  \qquad
  R=\min\{r\ge1:Y^{\mathrm R}_r=1\}.
\]
For \(x>0\), they are finite almost surely, since the probability of
\(m\) initial failures is \((1-x)^m\to0\). Their common mass function
is \(\Prb[L=r]=\Prb[R=r]=(1-x)^{r-1}x\) for \(r\ge1\).
They are independent because they depend on separate stream factors.

Let \(B^{\mathrm L}\) be the finite prefix of
\(Y^{\mathrm L}\).  If that prefix has a success, its first success is also
the first success of the infinite stream and \(\tau(B^{\mathrm L})=L\).  If
the prefix has no success, then \(L\) lies beyond it, so
\(L\ge |B^{\mathrm L}|+1=\tau(B^{\mathrm L})\). Hence
\(\tau(B^{\mathrm L})\le L\) whenever \(L\) is finite. The same proof gives
\(\tau(B^{\mathrm R})\le R\).  Consequently,
\[
  |\cX_u(\mu,A_u)|
  \le b-a-1
  =\tau(B^{\mathrm L})+\tau(B^{\mathrm R})-1
  \le L+R-1.
\]
The domination is therefore pointwise on a space where the finite lists and
the infinite streams share their initial bits. At \(x=1\), both streams begin
with a success almost surely and
\(L=R=1\).  At \(x=0\), the streams never succeed, so first-success variables
are not used; that outer point is null in the target-priority integral.

%% file: appendix/F_constant_certificate.tex
\section{Exact comparisons for the stated bases}\label{app:constant}

We prove both parts of \cref{prop:constant} by bounding a finite sum of
logarithms and its remaining tail. Positive series give rational bounds
for the logarithms, and summation by parts gives a telescoping estimate
for the tail.

\subsection{Bounding the series by rational quantities}

Put \(s_k=2\log k/((k+1)(k+2))\) for \(k\ge1\). Using
\(2/((k+1)(k+2))=2/(k+1)-2/(k+2)\), finite summation by parts gives
\begin{align*}
  \sum_{k=2}^K s_k
  &=\frac23\log2
    +\sum_{k=3}^K\frac2{k+1}\log\frac{k}{k-1}
    -\frac{2\log K}{K+2}.
\end{align*}
The boundary tends to zero.  Relabelling \(j=k-3\) gives
\begin{equation}\label{eq:abel-detail}
  \SeriesS=\frac23\log2+\sum_{j\ge0}a_j,
  \qquad
  a_j=\frac2{j+4}\log\!\left(1+\frac1{j+2}\right).
\end{equation}
All terms are nonnegative and are \(O(j^{-2})\), so the limiting operations
are justified by absolute convergence.

To bound the finite sum, we use the positive
expansion, valid for \(0\le z<1\),
\[
  \log\frac{1+z}{1-z}
  =2\sum_{i\ge0}\frac{z^{2i+1}}{2i+1}.
\]
Define the rational function
\[
  A_{14}(z)=2\left(
    \sum_{i=0}^{13}\frac{z^{2i+1}}{2i+1}
    +\frac{z^{29}}{1-z^2}
  \right).
\]
Every omitted denominator \(2i+1\) is at least one; hence the positive
remainder is at most the geometric tail and
\begin{equation}\label{eq:atanh-upper}
  \log\frac{1+z}{1-z}\le A_{14}(z).
\end{equation}
For an integer \(m\ge1\), set \(z=(2m+1)^{-1}\).  Then
\((1+z)/(1-z)=1+1/m\), so \eqref{eq:atanh-upper} is a rational upper bound
for every logarithm in \eqref{eq:abel-detail}.  The same choice with
\(m=1\) bounds \(\log2\).
For the lower direction, positivity of the omitted terms gives, for every
\(0<z<1\),
\begin{equation}\label{eq:atanh-lower}
  2\sum_{i=0}^{15}\frac{z^{2i+1}}{2i+1}
  <\log\frac{1+z}{1-z}.
\end{equation}

It remains to control the infinite tail.  For \(m\ge1\), the Taylor bound
\[
  \log(1+t)\le t-\frac{t^2}{2}+\frac{t^3}{3}
  \qquad(t\ge0)
\]
follows by differentiating the difference between the two sides.
Define \(Q(m)=2/m-3/(2m^2)+25/(18m^3)\).
Substituting \(t=1/m\), multiplying by \(2/(m+2)\), and clearing positive
denominators gives
\begin{equation}\label{eq:tail-telescoper}
  \frac2{m+2}\log\!\left(1+\frac1m\right)
  \le Q(m)-Q(m+1).
\end{equation}
Indeed, after the cubic logarithm upper bound is inserted, the remaining
slack equals a positive multiple of \(90m^2+103m+38\), divided by
\(18m^3(m+1)^3(m+2)\).
The term \(a_j\) in \eqref{eq:abel-detail} corresponds to \(m=j+2\).
Therefore the tail beginning at \(j=160\) satisfies
\begin{equation}\label{eq:tail-160}
  \sum_{j\ge160}a_j
  \le\sum_{m\ge162}(Q(m)-Q(m+1))
  =Q(162).
\end{equation}
The last equality follows by finite telescoping and \(Q(m)\to0\).

\subsection{Comparing the two target bases}

Apply \eqref{eq:atanh-upper} to \(\log2\) and to
\(a_0,\ldots,a_{159}\), and use \eqref{eq:tail-160}. Substitution gives
\begin{equation}\label{eq:head-exact}
  \frac23A_{14}(1/3)
  +\sum_{j=0}^{159}\frac2{j+4}
      A_{14}\!\left(\frac1{2(j+2)+1}\right)
  +Q(162)+10^{-9}
  <\frac{120356492}{100000000}.
\end{equation}
The inequality follows by clearing the positive denominators; the term
\(10^{-9}\) records a strict margin.

For \(q=1665987/500000\), take
\(z=(q-1)/(q+1)=1165987/2165987\). Clearing denominators also gives
\begin{equation}\label{eq:target-exact}
  \frac{120356492}{100000000}+10^{-9}
  <2\sum_{i=0}^{15}\frac{z^{2i+1}}{2i+1}.
\end{equation}
Combining \eqref{eq:abel-detail}, \eqref{eq:head-exact},
\eqref{eq:target-exact}, and \eqref{eq:atanh-lower} yields
\[
  \SeriesS
  <\frac{120356492}{100000000}
  <\log\frac{1+z}{1-z}
  =\log\frac{1665987}{500000}.
\]
Since \(\Cstar=e^{\SeriesS}\) and
\(1665987/500000=\explicitbase\), this proves
the first inequality in \eqref{eq:rate-comparisons}.

For the refined rate we reuse the same series upper bound, subtract a
rational lower bound on the payment, and compare with the smaller target.
The first four positive terms of \eqref{eq:atanh-lower} at \(z=1/3\)
already give the rational inequality
\begin{equation}\label{eq:log-two-lower}
  \frac{693}{1000}
  <2\sum_{i=0}^{3}\frac{(1/3)^{2i+1}}{2i+1}
  <\log2.
\end{equation}
Combining this with \eqref{eq:head-exact} and
\(\ChargeDelta=616029\log2/196608000\) gives
\begin{align*}
  \SeriesS-\ChargeDelta
  &<\frac{120356492}{100000000}
    -\frac{616029}{196608000}\frac{693}{1000}\\
  &=\frac{1968363197453}{1638400000000}
  <\frac{600697}{500000}.
\end{align*}

For the refined target, put \(q=2078/625\) and
\(z=(q-1)/(q+1)=1453/2703\).
Substitution into the sixteen-term lower estimate gives the finite rational
certificate
\begin{equation}\label{eq:refined-target-exact}
  \frac{600697}{500000}
  <2\sum_{i=0}^{15}\frac{z^{2i+1}}{2i+1}
  <\log\frac{1+z}{1-z}
  =\log\frac{2078}{625}.
\end{equation}
The first inequality follows by clearing the positive denominator
\(500000\prod_{i=0}^{15}(2i+1)2703^{31}\); the remaining numerator is
strictly positive. Together with
\eqref{eq:log-two-lower} and \(2078/625=\refinedbase\), this proves
the second inequality in \eqref{eq:rate-comparisons} and hence completes
\cref{prop:constant}.

%% file: appendix/G_global_slack.tex
\section{Details for the global slack refinement}\label{app:global-slack}

We give the chain-cut identity and logarithmic comparison used in
\cref{sec:global-slack}. The rotation correspondence and monotone
movement through stable partners are classical
\cite{IrvingLeather1986,GusfieldIrving1989}; see Chapters 2--3 of
\cite{GusfieldIrving1989}.

\subsection{Rotation orientation and chain cuts}\label{app:rotation-dictionary}

The usual orientation records rotations eliminated from the man-optimal
matching as an ideal. Reversing the poset and complementing each ideal
gives the dual poset \(\cR\) used here. List the stable partners of \(u\) as
\(w_0(u),\ldots,w_{q_u-1}(u)\), from best to worst.  The rotations involving
\(u\) form a chain of length \(q_u-1\).  If the ideal \(D\) contains \(c\)
members of this chain, then its matching \(\mu_D\) assigns
\(w_{q_u-1-c}(u)\) to \(u\).  In particular, two ideals give \(u\) the same
partner if and only if they have the same cut on the \(u\)-chain.

\begin{lemma}[Chain-cut forcing]\label{lem:chain-cut-forcing}
Suppose \(\rho\in D\) is a rotation involving a man \(p\).  If an ideal
\(E\) satisfies \(\mu_E(p)=\mu_D(p)\), then \(\rho\in E\).  More generally,
if fixing \(p\)'s partner forces a rotation \(\sigma\in E\) with
\(\rho<\sigma\), then ideal closure forces \(\rho\in E\).
\end{lemma}

\begin{proof}
An ideal meets the rotations involving \(p\) in an initial segment.  Equality
of the assigned partners is equality of the two chain cuts, so every rotation
of the \(p\)-chain contained in \(D\), including \(\rho\), is also contained
in \(E\).  The second assertion is the downset property.
\end{proof}

If \(\mu_D(u)=w_j(u)\), then \(\rho(D,u)\) in the main text is the
last included canonical rotation on the \(u\)-chain.  Its preferred endpoint
for \(u\) is \(w_j(u)\), and its other endpoint is \(w_{j+1}(u)\).  Thus
keeping \(\rho(D,u)\) in an ideal prevents the partner index of \(u\) from
moving past \(j\), exactly as used in \cref{lem:extra-witness}.

\subsection{Exact tail comparison}\label{app:global-tail-certificate}

We compare the binary choice exponent in the deletion bound with the
binomial entropy term at the threshold used in \cref{lem:average-charge}.
Let \(0<\alpha<1/2\) and \(k\le\alpha n\).  The binomial theorem gives the
standard estimate
\begin{equation}\label{eq:binomial-entropy}
  \sum_{i=0}^k\binom ni\le e^{nh(\alpha)}.
\end{equation}
Indeed, for every \(i\le k\),
\(\alpha^i(1-\alpha)^{n-i}\ge
\alpha^{\alpha n}(1-\alpha)^{(1-\alpha)n}=e^{-nh(\alpha)}\);
multiply the sum by this common lower bound and compare with
\((\alpha+1-\alpha)^n=1\).

For \(\alpha=47/1250\), exact rational logarithm bounds give
\begin{equation}\label{eq:binary-entropy-certificate}
  h(\alpha)<\frac{11559}{50000}\log2.
\end{equation}
Since \(1/4-\alpha/2=11560/50000\), we obtain
\begin{equation}\label{eq:entropy-margin-main}
  \left(\frac14-\frac\alpha2\right)\log2-h(\alpha)
  >\frac{\log2}{50000}.
\end{equation}
To verify \eqref{eq:binary-entropy-certificate}, use
\begin{align*}
  h(\alpha)&=
  \frac{47}{1250}\log\frac{1250}{47}
  +\frac{1203}{1250}\log\frac{1250}{1203},\\
  \log\frac{1250}{47}
  &=4\log2+2\log\frac54+\log\frac{50}{47},\qquad
  \log\frac{1250}{1203}=\log\frac{1+47/2453}{1-47/2453}.
\end{align*}
Apply the positive atanh upper bound \eqref{eq:atanh-upper} to
\(1/3,1/9,3/97,47/2453\).  If the resulting rational upper bound is denoted
by \(H^+\), direct cross-multiplication gives
\[
  H^+
  <\frac{11559}{50000}\frac{6931471}{10000000}.
\]
The first seven positive atanh terms at \(1/3\) give the independent rational
lower bound
\[
  \frac{6931471}{10000000}
  <2\sum_{i=0}^{6}\frac{(1/3)^{2i+1}}{2i+1}
  <\log2.
\]
These two rational comparisons prove \eqref{eq:binary-entropy-certificate}
and hence the entropy margin used in \cref{lem:average-charge}.